\documentclass[prx,reprint,superscriptaddress,longbibliography,nofootinbib]{revtex4-2}
\pdfoutput=1

\usepackage{graphicx}
\usepackage{multirow}
\usepackage{amsmath,amssymb,amsfonts}
\usepackage{amsthm}
\usepackage{mathrsfs}
\usepackage{xcolor}
\usepackage{textcomp}
\usepackage{booktabs}
\usepackage{physics}
\usepackage{float}
\usepackage[colorlinks=true,linkcolor=blue!60!black,citecolor=blue!60!black,urlcolor=blue!60!black]{hyperref}
\hypersetup{hypertexnames=false} % unique anchors for the algorithm floats
\makeatletter
\let\cm@floatnewfloat\newfloat
\let\newfloat\newfloat@ltx
\makeatother
\usepackage{algorithm} % after hyperref, as hyperref requires for the algorithm package
\makeatletter
\let\newfloat\cm@floatnewfloat
\renewcommand\fnum@algorithm{\fname@algorithm~\thealgorithm} % REVTeX's \newfloat drops the space before the number
\makeatother
\usepackage{algorithmicx}
\usepackage{algpseudocode}

\newcommand{\Ftwo}{\mathbb{F}_2}
\newcommand{\nkd}[3]{[\![#1,#2,#3]\!]}         % quantum code parameters
\newcommand{\Ufam}{\mathcal{U}}                % region family
\newcommand{\reg}[1]{U_{#1}}                   % region
\newcommand{\Vj}[1]{\mathcal{V}_{#1}}          % regions that see fault #1 (subset of \Ufam)
\newcommand{\ecp}[2]{e^{(#1)}_{#2}}            % copy of fault #2 in region #1
\newcommand{\ecpt}[3]{e^{(#1,#2)}_{#3}}        % copy at sweep #2
\newcommand{\ebar}[1]{\bar{e}_{#1}}            % copy average
\newcommand{\lam}[2]{\lambda_{#1,#2}}          % dual variable
\newcommand{\cst}[2]{\theta_{#1,#2}}           % regional cost
\newcommand{\dmax}{d_{\max}}
\newcommand{\ceil}[1]{\left\lceil #1 \right\rceil}
\newcommand{\PL}{P_{\mathrm{L}}}               % logical error rate per shot
\newcommand{\epsL}{\varepsilon_{\mathrm{L}}}   % logical error rate per round
\newcommand{\kD}{\kappa_{\mathrm{D}}}          % edge exposure score coefficients
\newcommand{\kTwo}{\kappa_{2}}
\newcommand{\kOne}{\kappa_{1}}
\newcommand{\kO}{\kappa_{\mathrm{O}}}
\newcommand{\RN}[2]{\ensuremath{\qty(R,S)=\qty(#1,#2)}} % Relay-BP setting

\begin{document}

\title{Consensus matching decoder for quantum low-density parity-check codes under circuit-level noise}

\author{Seok-Hyung Lee}
\email[Corresponding author: ]{seokhyunglee@skku.edu}
\affiliation{Department of Quantum Information Engineering \& Department of Quantum Engineering, Sungkyunkwan University, Suwon 16419, Republic of Korea}
\author{Jonghyun Lee}
\email{Jonghyun74.lee@lge.com}
\affiliation{Next-Generation Computing Research Lab., LG Electronics, Gangseo-gu, Seoul, Republic of Korea}
\author{Jinyoung Ha}
\email{jinyoung.ha@lge.com}
\affiliation{Next-Generation Computing Research Lab., LG Electronics, Gangseo-gu, Seoul, Republic of Korea}
\author{Byungkyu Ahn}
\email{Byungkyu.ahn@lge.com}
\affiliation{Next-Generation Computing Research Lab., LG Electronics, Gangseo-gu, Seoul, Republic of Korea}

\begin{abstract}
Quantum low-density parity-check (QLDPC) codes reduce the overhead of fault tolerance, but their circuit-level noise models contain many faults that flip three or more detectors and cannot be decomposed, ruling out direct minimum-weight perfect matching (MWPM).
However, state-of-the-art software implementations of MWPM decode the surface code up to hundreds of times faster than belief propagation (BP)-based decoders, motivating efforts to use MWPM for non-matchable codes.
Here we introduce \textit{consensus matching}, which repeatedly solves MWPM on overlapping graphlike regions and applies dual updates to their costs, so that the regions gradually agree on the faults they share.
With Relay-BP as the fallback and optional BP stages, we benchmark it on a $\nkd{144}{12}{12}$ bivariate bicycle code and a $\nkd{225}{9}{6}$ hypergraph product code.
Relative to Relay-BP alone, the largest reductions per benchmark are 4.0--9.1 times in mean and 6.4--6.8 times in 99.9th-percentile decoding time at equal logical error rate, and 1.7--3.0 times in logical error rate at equal mean decoding time.
These gains arise because most shots finish before the fallback and, where the regions agree, consensus matching is more accurate than the fallback.
Our work shows that matching can be the main stage of fast circuit-level decoders for QLDPC codes.
\end{abstract}

\maketitle

%% ==================================================================
\section{Introduction}\label{sec:intro}

Quantum low-density parity-check (QLDPC) codes can protect many logical qubits with far fewer physical qubits than the surface code~\cite{bravyi2024high,tillich2014quantum,gottesman2014fault,breuckmann2021quantum,xu2024constant}, and realizing this advantage requires decoders that are both accurate and fast under circuit-level noise~\cite{terhal2015quantum}.
A decoder receives a syndrome of the detector error model (DEM) of a circuit, which lists the elementary faults of the circuit together with the detectors and logical observables that each fault flips~\cite{gidney2021stim}.
For the surface code, every elementary fault either flips at most two detectors or can be decomposed into faults that do, so minimum-weight perfect matching (MWPM)~\cite{edmonds1965paths,dennis2002topological,higgott2025sparse} applies directly.
The circuits of QLDPC codes, in contrast, can contain many faults that flip three or more detectors and cannot be decomposed in this way.

Most decoders for QLDPC codes are therefore built on belief propagation (BP).
BP alone often fails to converge because of degeneracy and trapping sets~\cite{poulin2008iterative,raveendran2021trapping}, and a range of decoders compensate for this, including BP with ordered-statistics decoding (BP+OSD)~\cite{panteleev2021degenerate,roffe2020decoding}, localized statistics decoding~\cite{hillmann2025localized}, ambiguity clustering~\cite{wolanski2025ambiguity}, Relay-BP~\cite{muller2025relay}, beam search~\cite{ye2025beam} and GARI~\cite{maan2026gari}.
On hard syndromes, BP-based decoders such as Relay-BP need many more iterations~\cite{maurya2025fpga,maan2026gari}, so their software implementations on CPUs typically have long tails in the distribution of decoding times.

These tails matter for real-time decoding, because a decoder that cannot keep up with the rate at which syndromes are generated accumulates a backlog~\cite{terhal2015quantum,skoric2023parallel}, a problem that is also addressed by trading accuracy for speed and by switching between decoders~\cite{delfosse2023choose,toshio2025decoder}.
Nevertheless, most decoding studies report only the mean decoding time; one exception is beam search~\cite{ye2025beam}, for which the 99.9th percentile of the decoding time has been reported for the $\nkd{144}{12}{12}$ bivariate bicycle code (BB144)~\cite{bravyi2024high}.

Matching decoders are much faster.
On a graphlike model, in which every fault flips at most two detectors, MWPM finds a minimum-weight correction exactly.
The sparse blossom algorithm implemented in PyMatching explores only a small part of the detector graph around the detection events, with a running time that scales almost linearly with the number of detectors~\cite{higgott2025sparse}, whereas BP updates the messages on every edge of the decoding graph in each iteration~\cite{muller2025relay}.
For rotated surface-code memories with distances $d=5$, 9 and 13 under standard depolarizing (SD6) noise~\cite{gidney2021fault} at $p=0.001$--$0.003$, the mean decoding time of PyMatching is 5.8--590 times shorter than that of Relay-BP (Supplementary Note~1, Supplementary Table~1 and Supplementary Fig.~1).
This speed has motivated a line of work that extends matching to models that are not graphlike.

How matching can be extended depends on whether the faults that flip more than two detectors can be decomposed into graphlike components.
In the surface code, a Y error decomposes into an X component and a Z component that each flip at most two detectors, and correlated matching~\cite{fowler2013optimal}, belief-matching~\cite{higgott2023improved} and ensembling and reweighting methods~\cite{shutty2026harmony,jones2024libra,tian2025irmwpm} improve the accuracy by restoring part of the correlation that this decomposition discards.
In color codes, by contrast, a single-qubit error flips up to three checks of the same type and cannot be decomposed in this way.
Color-code decoders therefore apply MWPM to restricted lattices, each of which keeps the checks of only two of the three colors, and combine the results by lifting~\cite{delfosse2014decoding,kubica2023efficient}, join the restricted lattices into a single graph~\cite{sahay2022decoder,gidney2023new} or match on them in sequence~\cite{lee2025color}.
Each restricted lattice is thus a graphlike part of a model that is not graphlike, and it is defined by the three-coloring of the code lattice.

Matching-based decoders have recently been proposed also for BB codes and other two-dimensional topological codes.
Symmetry matching~\cite{sahay2026matching} runs MWPM on graphs constructed from the symmetries of the code, optionally followed by simplex-code decoding to choose consistent logical bits, and generalized matching~\cite{tan2026matching} projects the syndrome onto several toric-code sectors and lifts the MWPM results of the sectors.
These works showed that matching-based decoding of BB144 can approach BP+OSD under code-capacity noise, and the latter comes with analytical guarantees on the correctable distance and on a circuit-level threshold.
However, both methods rely on the two-dimensional topological structure of the code, namely its equivalence to copies of the toric code, their numerical tests are limited to translation-invariant codes under code-capacity and phenomenological noise, and neither reports decoding times.

Without such a structure, the DEM can still be split into overlapping regions that are each graphlike, but the matchings of different regions may then disagree on whether a fault they share has occurred.
Enforcing agreement on shared variables with multipliers is the idea behind dual decomposition, Lagrangian relaxation, progressive hedging and the alternating direction method of multipliers~\cite{komodakis2011mrf,sontag2011introduction,fisher1981lagrangian,rockafellar1991scenarios,watson2011progressive,boyd2011distributed}, which have been used in classical decoding to decompose linear-programming decoding~\cite{feldman2005using,barman2013decomposition} and in the divide-and-concur decoder~\cite{gravel2008divide,yedidia2011divide}.
Here we choose the subproblems to be MWPM problems on graphlike regions, so that each subproblem is solved quickly and exactly.

In this work, we develop \textit{consensus matching}, a decoder for circuit-level DEMs of QLDPC codes that splits the decoding problem into overlapping graphlike regions.
In each sweep, the decoder solves MWPM in every region and, if the regions disagree on a shared fault, updates the regional costs.
Once the regions agree, the decoder returns a correction that satisfies the syndrome; if they do not agree within a budget of $B$ sweeps, an interchangeable fallback decoder, which is Relay-BP in this work, decodes the syndrome instead.
To build the regions, we introduce the \textit{edge exposure score}, which measures how often probable faults appear as matching edges in several regions, and two generators that aim to maximize it; they give a family of $Q=3$ regions, the smallest possible size, for BB144 and a family of $Q=6$ regions for a $\nkd{225}{9}{6}$ hypergraph product code (HGP225).
In three benchmark settings (BB144 at physical error rates $p=0.001$ and $0.003$, and HGP225 at $p=0.001$, all under SD6 noise), consensus matching reaches the logical error rates of Relay-BP alone with shorter decoding times; the largest reductions per setting are 4.0--9.1 times in the mean and 6.4--6.8 times in the 99.9th percentile.
We further show that consensus matching corrects most of the failures of the fallback on the shots that reach agreement, and that the edge exposure score correlates strongly with the agreement rate, the fraction of shots on which the regions reach agreement, at small sweep budgets.

%% ==================================================================
\section{Results}\label{sec:results}

%% ------------------------------------------------------------------
\subsection{Consensus decoding over graphlike regions}\label{sec:consensus}

\begin{figure*}[t]
  \centering
  \includegraphics[width=\textwidth]{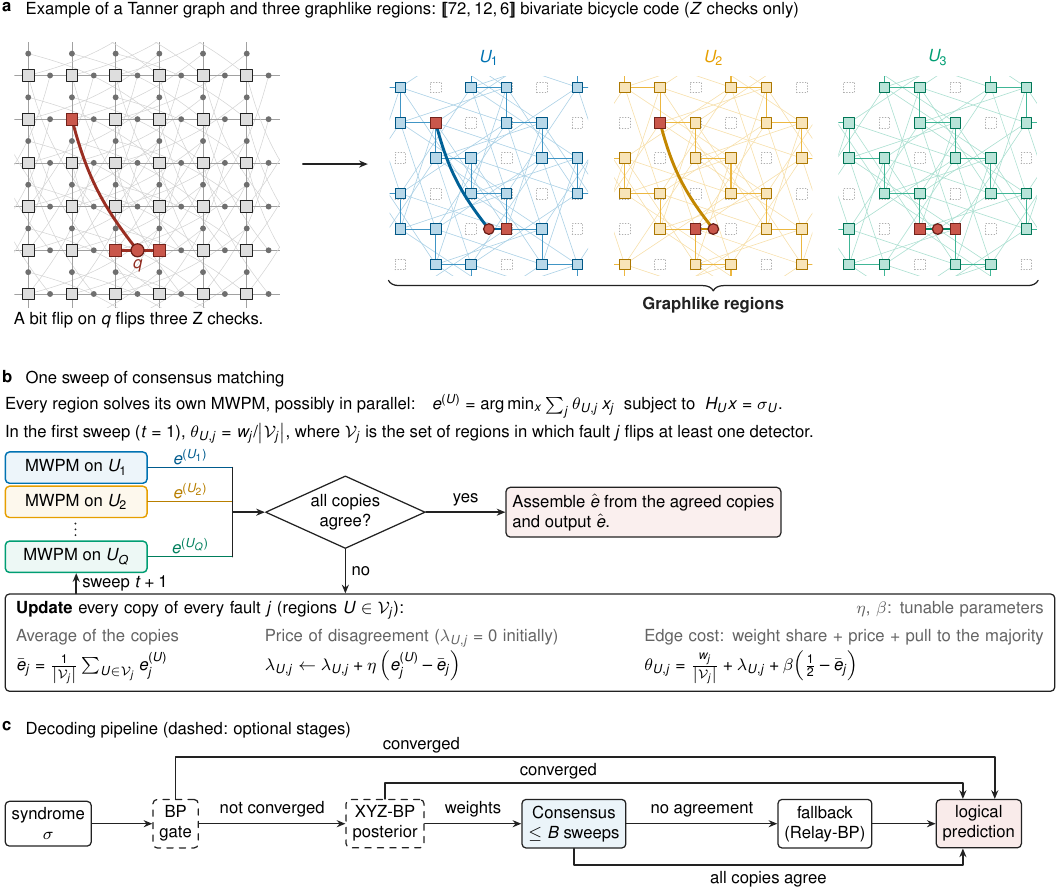}
  \caption{\textbf{Consensus decoding over graphlike regions.}
  \textbf{a}~Tanner graph of the $\nkd{72}{12}{6}$ BB code restricted to the Z checks and to bit flips on data qubits (squares, checks; circles, qubits), drawn on a $6\times6$ torus on which faint lines lead to distant checks, together with an example of three graphlike regions.
  Each region panel shows the checks of the region (colored squares; dashed squares mark the omitted checks) and the matching edges joining the two checks that each bit flip leaves in the region.
  A bit flip $q$ that flips three Z checks becomes an edge between two checks in every region (thick lines).
  \textbf{b}~One sweep.
  Regional MWPM gives the copies $e^{(U_1)},\dots,e^{(U_Q)}$; if the copies of every fault agree, the assembled correction is returned, and otherwise the copy averages $\bar e$, the prices of disagreement $\lambda$ and the edge costs $\theta$ of the next sweep are updated in turn.
  The first sweep uses the costs $w_j/\abs{\Vj{j}}$ with $\lambda=0$, and $\eta$ and $\beta$ are tunable step sizes.
  \textbf{c}~Decoding pipeline consisting of an optional BP gate, which returns its result if BP converges, optional XYZ-BP, which returns its result if it converges and otherwise passes its posterior probabilities to consensus matching as weights, consensus matching, and a fallback decoder (Relay-BP in this work).}
  \label{fig:schematic}
\end{figure*}

Figure~\ref{fig:schematic} outlines the decoder: the detectors are split into overlapping graphlike regions (Fig.~\ref{fig:schematic}a), each sweep solves MWPM in every region and updates the regional costs if the regions disagree on a shared fault (Fig.~\ref{fig:schematic}b), and the agreed correction is used within a decoding pipeline (Fig.~\ref{fig:schematic}c).

The DEM of a circuit defines a decoding problem, which we describe by a parity-check matrix $H\in\Ftwo^{M\times N}$, an action matrix $A\in\Ftwo^{K\times N}$ and a prior probability vector $p\in[0,1/2)^N$.
The entry $H_{ij}$ indicates whether detector $i$ detects fault $j$ occurring alone, $A_{ij}$ indicates whether fault $j$ alone flips logical observable $i$, and fault $j$ occurs independently with probability $p_j$, so the problem has $M$ detectors, $N$ faults and $K$ logical observables.
Given a syndrome $\sigma\in\Ftwo^{M}$, a most-likely-error decoder, which returns the correction $e$ with the largest likelihood $\prod_{j=1}^{N}(1-p_j)^{1-e_j}p_j^{e_j}$ among those with $He=\sigma$, solves the minimum-weight problem
\begin{equation}
  \begin{gathered}
    \hat e = \arg\min_{e\in\Ftwo^{N}} \sum_{j=1}^{N} w_j e_j
    \quad\text{subject to}\quad He=\sigma,\\
    w_j=\log\frac{1-p_j}{p_j},
  \end{gathered}
  \label{eq:mwe}
\end{equation}
after which $A\hat e$ predicts the logical observables.
When every column of $H$ has weight at most two, MWPM solves Eq.~\eqref{eq:mwe} exactly.

In general, a column of $H$ can have weight three or more, like that of the bit flip $q$ in Fig.~\ref{fig:schematic}a.
A region family $\Ufam=\qty{\reg{1},\dots,\reg{Q}}$ is a collection of possibly overlapping sets of detectors such that every fault flips at most two detectors within each region and the regions together contain every detector (Fig.~\ref{fig:schematic}a), that is,
\begin{gather}
  \abs{\qty{i\in U: H_{ij}=1}}\le2 \quad\text{for all } U\in\Ufam \text{ and } j\in[N], \nonumber\\
  \textstyle\bigcup_{U\in\Ufam}U=[M],
  \label{eq:family}
\end{gather}
where $[M]=\qty{1,\dots,M}$ and $[N]=\qty{1,\dots,N}$.
Let
\begin{equation}
  \Vj{j}=\qty{U\in\Ufam: H_{ij}=1 \text{ for some } i\in U}
  \label{eq:vj}
\end{equation}
be the set of regions in which fault $j$ flips at least one detector.
Fault $j$ then has a copy $\ecp{U}{j}$ in each region $U\in\Vj{j}$, and each copy carries the cost $w_j/\abs{\Vj{j}}$.
With $H_U$ and $\sigma_U$ the restrictions of $H$ and $\sigma$ to the detectors in $U$, the problem
\begin{align}
  &\min \sum_{U\in\Ufam}\sum_{j:\,U\in\Vj{j}} \frac{w_j}{\abs{\Vj{j}}}\, \ecp{U}{j} \nonumber\\
  &\text{subject to}\quad H_U e^{(U)}=\sigma_U \ \text{for all } U\in\Ufam, \nonumber\\
  &\phantom{\text{subject to}}\quad \ecp{U}{j}=e_j \ \text{for all } U\in\Vj{j},
  \label{eq:split}
\end{align}
which imposes the local syndrome constraints together with the agreement of all copies, has the same solutions as Eq.~\eqref{eq:mwe}.

Relaxing the agreement constraints with multipliers $\lam{U}{j}$ splits Eq.~\eqref{eq:split} into independent regional problems, and a proximal term from progressive hedging~\cite{rockafellar1991scenarios} pulls the copies towards their average (Algorithm~\ref{alg:consensus}).
At sweep $t$, region $U$ solves
\begin{align}
  \cst{U}{j}^{(t)} &= \frac{w_j}{\abs{\Vj{j}}} + \lam{U}{j}^{(t)} + \beta\qty(\tfrac12-\ebar{j}^{(t-1)}),
  \label{eq:cost}\\
  e^{(U,t)} &= \arg\min_{x}\ \sum_{j:\,U\in\Vj{j}} \cst{U}{j}^{(t)}\, x_j \nonumber\\
  &\qquad\text{subject to}\quad H_U x=\sigma_U.
  \label{eq:regional}
\end{align}
where $\ebar{j}^{(t)}=\abs{\Vj{j}}^{-1}\sum_{U\in\Vj{j}}\ecpt{U}{t}{j}$ is the average of the copies of fault $j$ in sweep $t$.
Because every column of $H_U$ has weight at most two, Eq.~\eqref{eq:regional} is an MWPM problem on the matching graph of $U$, and the $Q$ regional problems can be solved in parallel.
The decoder then updates the multipliers as
\begin{equation}
  \lam{U}{j}^{(t+1)} = \lam{U}{j}^{(t)} + \eta\qty(\ecpt{U}{t}{j}-\ebar{j}^{(t)}).
  \label{eq:dual}
\end{equation}
The multipliers start from $\lam{U}{j}^{(1)}=0$, and the $\beta$ term is absent in the first sweep, when no copy average is available.
The step size $\eta$ sets how strongly the costs respond to disagreement: Eq.~\eqref{eq:dual} raises the cost of fault $j$ in the regions whose copy lies above the average and lowers it in the regions whose copy lies below it.
The step size $\beta$ sets the pull towards the majority: faults selected by most copies ($\ebar{j}>1/2$) become cheaper in every region, and faults rejected by most copies become more expensive.

Once all copies agree, the decoder assembles $\hat e$ and returns it.
Without agreement, it stops after $B$ sweeps, or earlier if the state that a sweep leaves, namely the multipliers and the copy averages, repeats: the iteration then cycles and never reaches agreement, so the shot is passed to the next stage of the pipeline without spending the remaining sweeps (see Methods).

%% ------------------------------------------------------------------
\subsection{Full decoding pipeline}\label{sec:fullpipeline}

Consensus matching forms one stage of a decoding pipeline (Fig.~\ref{fig:schematic}c).
Unless stated otherwise, we decode the X-type and Z-type detectors of a Calderbank--Shor--Steane (CSS) code separately (XZ-decoding), which discards the correlations between the X and Z components of Y faults, and we call the DEM restricted to the Z-type detectors the Z model.

The pipeline has four stages.
An optional BP gate runs a short BP and returns its result if BP converges.
Otherwise, an optional XYZ-BP stage runs BP on the joint XYZ model, which contains both X-type and Z-type detectors, so that its posterior probabilities reflect the correlations between the X and Z components of Y faults; it returns its result if BP converges.
Consensus matching then runs for at most $B$ sweeps, and if the regions do not reach agreement, a fallback decoder, which can be chosen freely, decodes the syndrome.
Without XYZ-BP, consensus matching uses the prior weights $w_j$ of Eq.~\eqref{eq:mwe}, which we call physical weights; with XYZ-BP, the posteriors become the matching weights on the Z model as in belief-matching~\cite{higgott2023improved}, which we call XYZ-BP posterior weights.

Consensus matching can also decode the joint XYZ model directly (XYZ-decoding).
Added to a Relay-BP setting for BB144 at $p=0.003$, it then removes 43\% of the logical errors of that setting, but every configuration takes more than 0.2\,s per shot on average, so we treat this case separately in Supplementary Note~2 (Supplementary Table~2 and Supplementary Fig.~2).

%% ------------------------------------------------------------------
\subsection{Constructing graphlike region families}\label{sec:families}

\begin{figure*}[t]
  \centering
  \includegraphics[width=\textwidth]{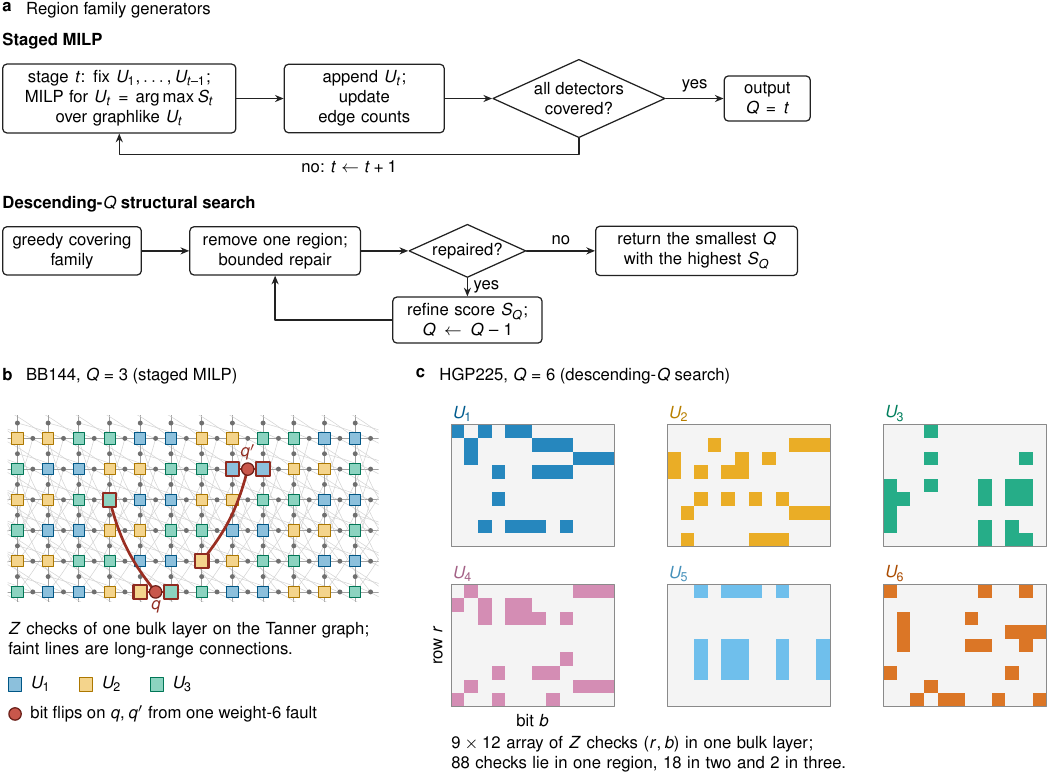}
  \caption{\textbf{Graphlike region families.}
  \textbf{a}~Flow of the staged MILP and of the descending-$Q$ structural search; both generators aim to maximize the edge exposure score $S_Q$ of Eq.~\eqref{eq:score}.
  \textbf{b}~BB144 family with $Q=3$ on the Tanner graph of one bulk layer of Z checks, drawn as in Fig.~\ref{fig:schematic}a, with each check colored by the region that contains it.
  Each region contains all 72 checks of the first detector layer ($\ell=0$) and the same 24-check class in each of the following 13 layers.
  The highlighted weight-6 fault, a hook error of an X-check ancilla, flips the data qubits $q$ and $q'$ and therefore six checks, two in each region.
  \textbf{c}~Bulk check layout of the HGP225 family with $Q=6$, with checks $(r,b)$ defined in Methods.
  Every region contains all 108 checks of the first layer, the same 20--24 checks in each bulk layer $\ell=1,\dots,6$, and 20--26 checks in the last layer $\ell=7$.}
  \label{fig:families}
\end{figure*}

Consensus matching takes a region family as input.
A good family has a small number $Q$ of regions and exposes probable faults in several regions as ordinary edges, that is, as edges between two detectors.

A fault that flips $d$ detectors can place at most two of them in one region, so $Q\ge\ceil{\dmax/2}$, where $\dmax$ is the largest number of detectors flipped by a fault.
We combine three criteria for a good family, namely (i) a small $Q$, (ii) the exposure of probable faults as ordinary edges, and (iii) limited overlap between regions, into the edge exposure score of an ordered family $\qty(\reg{1},\dots,\reg{Q})$,
\begin{align}
  S_Q ={}& \frac{\kD}{M}\sum_{a=1}^{Q}\abs{\reg{a}}
  + \sum_{j=1}^{N}\pi_j\qty(\kTwo c^{(2)}_j+\kOne c^{(1)}_j) \nonumber\\
  &- \frac{\kO}{M\,h_Q}\sum_{a=2}^{Q}\frac{1}{a-1}\sum_{b<a}\abs{\reg{a}\cap\reg{b}},
  \label{eq:score}
\end{align}
where $\pi_j=p_j/\sum_\ell p_\ell$ is the normalized fault probability, $c^{(q)}_j=\abs{\qty{a: k_j(\reg{a})=q}}$ is the number of regions in which fault $j$ flips exactly $q$ detectors, with $k_j(U)=\abs{\qty{i\in U: H_{ij}=1}}$, and $h_Q=\sum_{t=1}^{Q-1}1/t$ with $h_1=1$.
The first term rewards large regions, so that few regions suffice to cover the detectors (i), the second counts the regions in which probable faults appear as ordinary edges or as boundary edges, which join one detector to the boundary (ii), and the third penalizes overlap with earlier regions (iii).
We use $\qty(\kD,\kTwo,\kOne,\kO)=\qty(0.25,1,0.2,0.2)$.
The score increases whenever a detector is added to a region without violating the graphlike condition, so it favors regions that are as large as possible.

We propose two family generators based on the edge exposure score.
The first, the staged mixed-integer linear program (MILP), selects one region per stage by solving an MILP that maximizes the score $S_t$ of the first $t$ regions with the earlier regions fixed, and it stops at the first stage at which the regions cover all detectors (Fig.~\ref{fig:families}a).
To keep the programs small when the same syndrome extraction circuit repeats in the bulk, we assign the detectors of the same check in different rounds to regions periodically in time.

Even after this reduction, the programs can remain too hard to solve.
In that case we use the second generator, the descending-$Q$ structural search, a heuristic that starts from a greedy covering family and repeatedly removes one region, restores the cover with a bounded randomized repair and refines the result with respect to $S_Q$ (Fig.~\ref{fig:families}a).
It solves no MILP and is therefore fast, but it guarantees optimality at no stage, and the minimality of $Q$ is certified only when $Q$ reaches the lower bound.
See Methods for the details of the score and the two generators.

%% ------------------------------------------------------------------
\subsection{Benchmark codes and their region families}\label{sec:benchmarks}

\begin{table}[t]
  \caption{\textbf{Benchmark settings and region families.}
  Fault counts are taken after merging faults with identical detector and observable supports.
  The generation time is that of the one-time precomputation that builds the family on an Apple M5 Max CPU: the wall time of three MILP stages on one thread for BB144, and the total CPU time of one descending-$Q$ search run with ten worker processes for HGP225 (85\,s of wall time).}
  \label{tab:settings}
  \centering
  \small
  \begin{tabular}{@{}lcc@{}}
    \toprule
    & BB144 & HGP225 \\
    \midrule
    Code & $\nkd{144}{12}{12}$ & $\nkd{225}{9}{6}$ \\
    Syndrome rounds $r$ & 12 & 6 \\
    Physical qubits & 288 & 441 \\
    Detectors $M$ (Z checks) & 1,008 & 864 \\
    Faults $N$ & 8,784 & 8,001 \\
    \quad flipping $\ge3$ detectors & 7,920 & 7,353 \\
    Lower bound $\ceil{\dmax/2}$ & 3 & 3 \\
    Family size $Q$ & 3 & 6 \\
    Generator & staged MILP & descending-$Q$ \\
    Generation time & 1,815\,s & 133\,s \\
    Physical error rates $p$ & $10^{-3}$, $3\times10^{-3}$ & $10^{-3}$ \\
    Step sizes $\qty(\eta,\beta)$ & $\qty(2,2.83)$ & $\qty(2,2)$ \\
    \bottomrule
  \end{tabular}
\end{table}

As examples, we study the $\nkd{144}{12}{12}$ bivariate bicycle (BB) code~\cite{bravyi2024high} and a $\nkd{225}{9}{6}$ hypergraph product (HGP) code~\cite{tillich2014quantum,kang2025quits}, which we call BB144 and HGP225.
For both codes we generate Z-basis memory circuits with QUITS~\cite{kang2025quits} whose number of syndrome rounds equals the code distance, assume the uniform circuit-level noise model SD6~\cite{gidney2021fault} and decode the Z model (Table~\ref{tab:settings}).
In both Z models, more than 90\% of the faults flip three or more detectors, and the largest number of detectors flipped by a fault is $\dmax=6$, so a family needs at least $Q=3$ regions.
We generate the BB144 family at $p=0.003$ and the HGP225 family at $p=0.001$, and use the BB144 family also at the other values of $p$, because the score hardly depends on $p$ (see Methods).

\begin{figure*}[t]
  \centering
  \includegraphics[width=\textwidth]{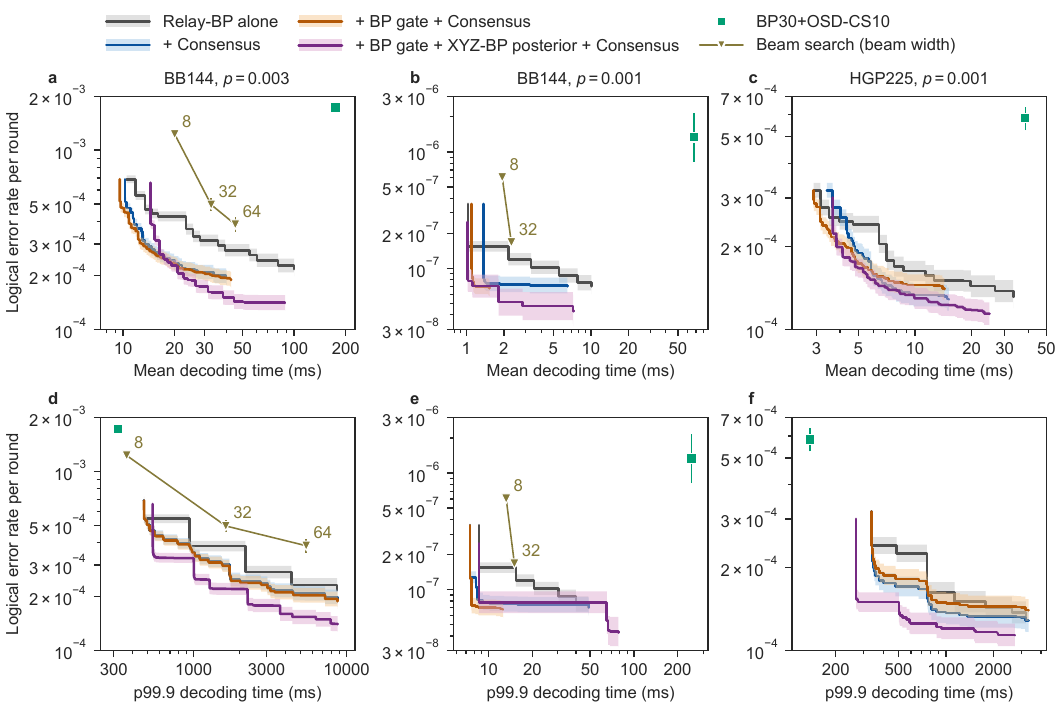}
  \caption{\textbf{Runtime and logical error rate frontiers.}
  The columns show BB144 at $p=0.003$, BB144 at $p=0.001$ and HGP225 at $p=0.001$, and the rows show the logical error rate per round against the mean (\textbf{a}--\textbf{c}) and the p99.9 (\textbf{d}--\textbf{f}) of the decoding time per shot.
  Step lines are the frontiers of the four families: gray, (i) Relay-BP alone with $R\in\qty{64,128,301,601,1201}$ and $S\in\qty{1,2,3,5,7,9}$; blue, (ii) + Consensus with $B=1,2,4,\dots,16384$; orange, (iii) + BP gate + Consensus; purple, (iv) + BP gate + XYZ-BP posterior + Consensus, where (iii) and (iv) also use six BP gate settings.
  Green squares show BP30+OSD-CS10, and olive triangles in the BB144 columns show beam search, labeled by beam width.
  Decoding times are measured in a single process on one thread of an Apple M4 CPU over 100,000 shots.
  Shaded bands along the frontiers and error bars are Wilson 95\% intervals.}
  \label{fig:frontier}
\end{figure*}

For BB144, we apply the staged MILP with period one, that is, the detectors of each check in the bulk layers are assigned to the same regions, and all three stages are solved to optimality.
The resulting family reaches the lower bound $Q=3$ and therefore has the minimum size.
Each region consists of the whole first detector layer and one 24-check class repeated in every later layer (Fig.~\ref{fig:families}b).
The three classes partition the 72 checks in a brick pattern in which every weight-6 fault flips two checks in each region, and 24 checks is the largest number that one region can contain in a layer.
The descending-$Q$ search reproduces this family up to a lattice translation and a permutation of the regions (see Methods), which shows that it reaches a certified reference on BB144.

For HGP225, the staged MILP did not solve even its first stage to optimality in about four hours, so we use the descending-$Q$ search instead.
With four random seeds, it reduced greedy families with $Q=7$ or 8 to $Q=6$, while all repair attempts at $Q=5$ failed; we select the family with the highest score ($S_6=1.958$).
Its regions contain 248--276 detectors, and of the 108 bulk checks, 88 belong to one region, 18 to two and 2 to three (Fig.~\ref{fig:families}c).

The step sizes $\qty(\eta,\beta)$ of Table~\ref{tab:settings} are selected by a grid search; see Methods for the details of the circuits, the family generation and this search.

%% ------------------------------------------------------------------
\subsection{Runtime-accuracy frontier analysis}\label{sec:performance}

\begin{figure*}[t]
  \centering
  \includegraphics[width=\textwidth]{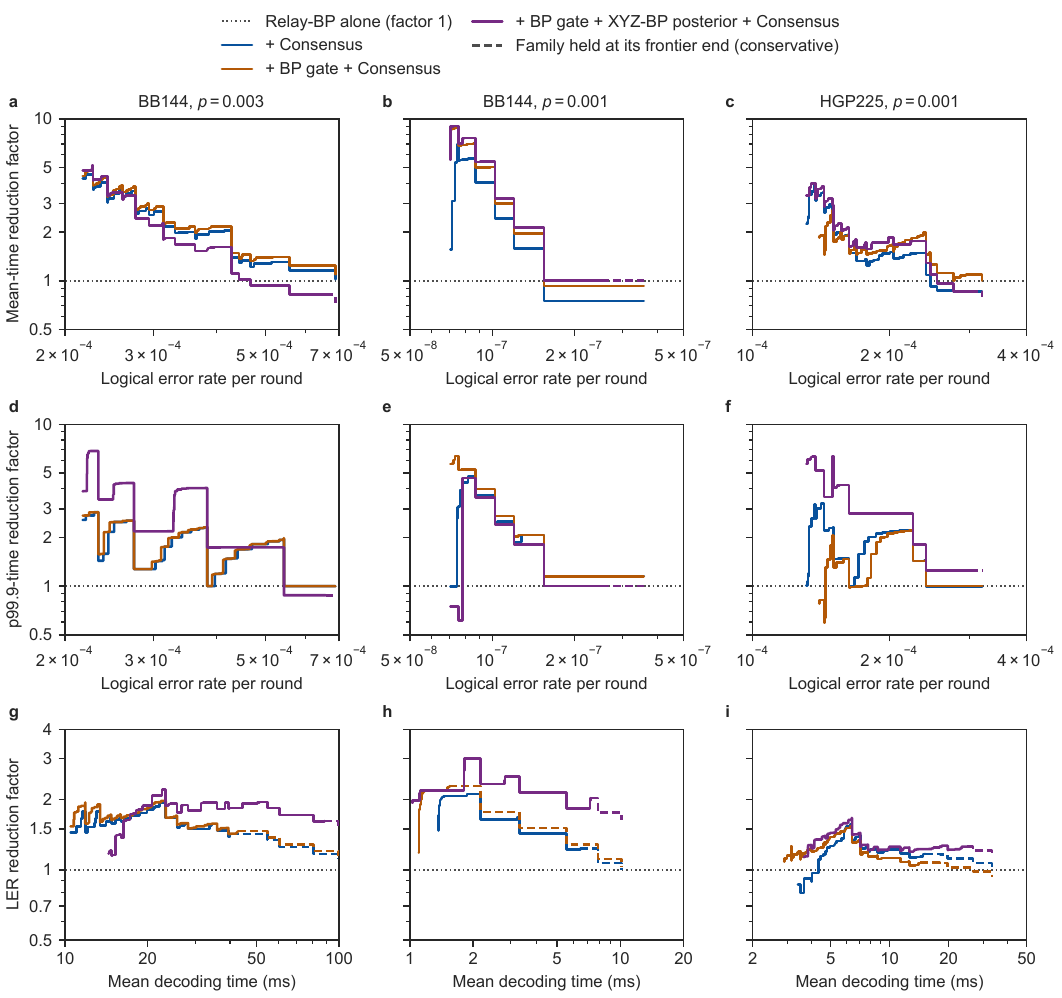}
  \caption{\textbf{Reduction factors over Relay-BP alone.}
  The columns are as in Fig.~\ref{fig:frontier}.
  \textbf{a}--\textbf{c}~Mean decoding time of the Relay-BP-alone frontier divided by that of the frontier of each family at equal logical error rate.
  \textbf{d}--\textbf{f}~The same for the p99.9 decoding time.
  \textbf{g}--\textbf{i}~Logical error rate of the Relay-BP-alone frontier divided by that of the frontier of each family at equal mean decoding time.
  Solid lines cover the range in which the two frontiers overlap; dashed lines are a conservative extension that holds the family at the end value of its frontier (not a statistical lower bound); dotted horizontal lines mark a factor of one.}
  \label{fig:ratios}
\end{figure*}

\begin{figure*}[t]
  \centering
  \includegraphics[width=\textwidth]{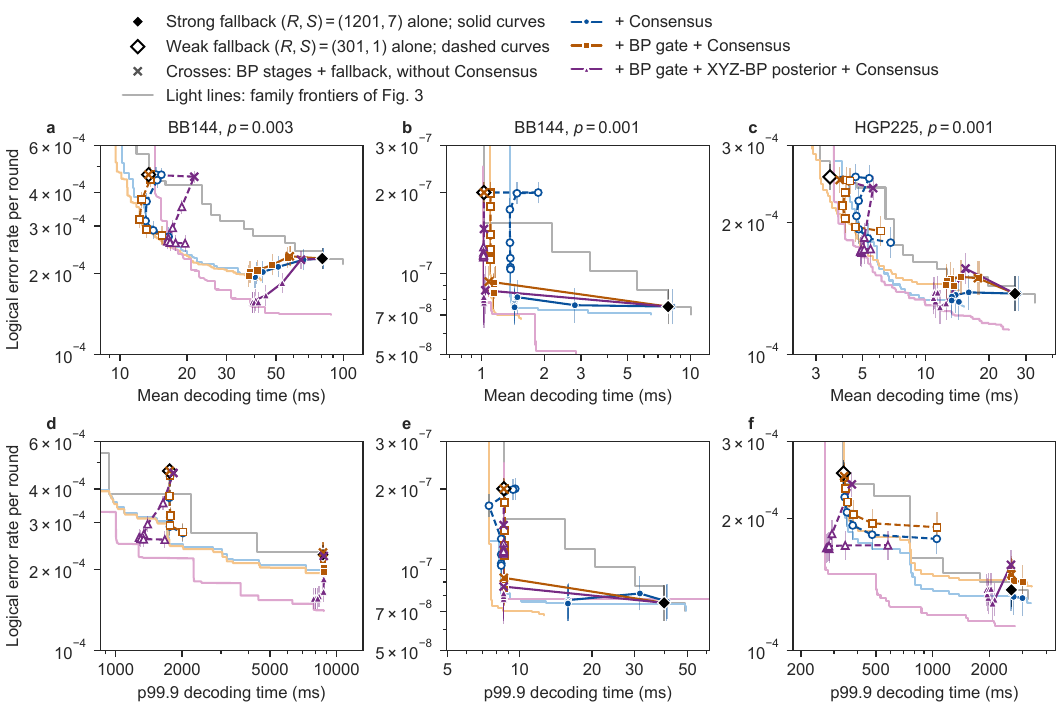}
  \caption{\textbf{Adding components to a weak and a strong fallback.}
  The axes are as in Fig.~\ref{fig:frontier}.
  Diamonds are Relay-BP alone with the weak fallback \RN{301}{1} (open) and the strong fallback \RN{1201}{7} (filled), the same in all three settings.
  From each diamond, three curves add consensus matching, a BP gate and consensus matching, or a BP gate, XYZ-BP posterior weights and consensus matching to the same fallback, with $B$ increasing fourfold from 4 to 16384; the curves from the weak fallback are dashed with open symbols, and those from the strong fallback are solid with filled symbols.
  On each curve with a BP gate, a cross marks the same pipeline without consensus matching ($B=0$), in which the shots not finished by the BP stages go directly to the fallback.
  The settings of each stage are listed in Supplementary Table~5.
  Faint lines are the family frontiers of Fig.~\ref{fig:frontier}, and error bars are Wilson 95\% intervals.}
  \label{fig:ladder}
\end{figure*}

We now evaluate the full decoding pipeline in three benchmark settings: BB144 at $p=0.001$ and $0.003$, and HGP225 at $p=0.001$.
We measure the logical error rate per round, $\epsL=1-\qty(1-\PL)^{1/r}$, where $\PL$ is the logical error rate per shot and $r$ is the number of syndrome rounds, together with the mean and the 99.9th percentile (p99.9) of the decoding time per shot.
We compare four decoder families that share the same Relay-BP settings as the fallback: (i) Relay-BP alone, (ii) + Consensus, (iii) + BP gate + Consensus, and (iv) + BP gate + XYZ-BP posterior + Consensus, where families (ii) and (iii) use physical weights.
Each family contains many configurations that differ in the Relay-BP setting, the sweep budget $B$ and the BP gate setting (see Methods), so we compare the families through their frontiers, formed by the lowest logical error rate reachable within each decoding time.

Figure~\ref{fig:frontier} presents the frontiers of the four families together with two external baselines, beam search~\cite{ye2025beam} and BP30+OSD-CS10~\cite{roffe2020decoding}.
At equal logical error rate, Relay-BP alone already has a shorter mean decoding time than both baselines, so we use it as the reference.
The consensus families advance this reference frontier in all three settings (Fig.~\ref{fig:ratios}): the largest observed reductions per setting are 4.0--9.1 times in the mean decoding time and 6.4--6.8 times in the p99.9 at equal logical error rate, and 1.7--3.0 times in the logical error rate at equal mean decoding time.
Representative configurations that lie close to the frontiers of both the mean and the p99.9 decoding time are marked on the frontiers in Supplementary Fig.~3 and listed with their numerical results in Supplementary Tables~3 and~4 (Supplementary Note~3).
The variant of family (iv) without a BP gate, in which XYZ-BP runs on every shot, is also shown there; it is slower at nearly the same lowest logical error rate, so we do not consider it further.

Among the three consensus families, none is the best in every metric, and the choice is mainly one between the two kinds of weights.
With physical weights, the gain lies almost entirely in the decoding time: the lowest logical error rate of these families is at most 13\% below that of Relay-BP alone.
XYZ-BP posterior weights lower this floor further, to as much as 39\% below that of Relay-BP alone, since they carry the correlations between the X and Z components of Y faults into the matching weights.
This gain requires an additional BP run on the joint model, however, so at equal mean decoding time the XYZ-BP posterior family is the better choice only above a certain time, between about 2 and 20\,ms depending on the setting, and the physical-weight families are preferable below it (Fig.~\ref{fig:ratios}g--i).

The tail of the decoding time behaves differently.
In the two settings with long runtime tails, BB144 at $p=0.003$ and HGP225, the largest reduction of the p99.9 with XYZ-BP posterior weights is about twice that with physical weights (Fig.~\ref{fig:ratios}d,f).
We attribute this advantage to the fallback: the XYZ-BP posterior family reaches the same logical error rate with a weaker fallback, and the runtime tail of Relay-BP changes strongly with $\qty(R,S)$, as we show in the next subsection.

%% ------------------------------------------------------------------
\subsection{Effect of consensus on a fixed fallback}\label{sec:fallback}

\begin{figure*}[t]
  \centering
  \includegraphics[width=\textwidth]{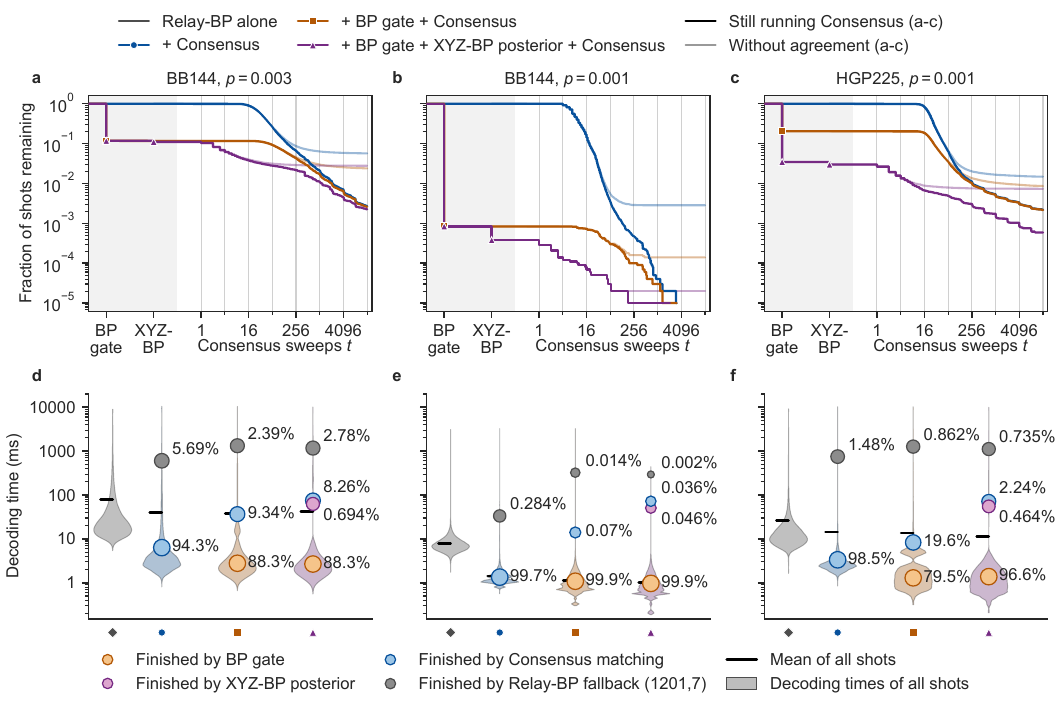}
  \caption{\textbf{Shots remaining after each decoding stage and decoding times of the shots finished by each stage.}
  The three decoders of Fig.~\ref{fig:ladder} with $B=16384$ on the 100,000 shots of each setting.
  \textbf{a}--\textbf{c}~Fraction of shots not yet decoded after the BP gate, after XYZ-BP and after each number $t$ of consensus sweeps.
  In the consensus stage, solid lines include only the shots on which consensus matching is still running, and faint lines also include the shots that stopped early without agreement because a repeated state of the iteration was detected.
  The fallback decoder receives the shots of the faint lines: with budget $B$, it decodes the fraction given by the faint line at $t=B$.
  \textbf{d}--\textbf{f}~Distribution of the decoding time per shot with the strong fallback \RN{1201}{7}, for Relay-BP alone (gray) and for the three decoders.
  Each circle marks the mean decoding time of the shots finished by one stage; the fraction of these shots is written beside it, and its area grows with this fraction.
  Black ticks mark the mean over all shots.}
  \label{fig:stageflow}
\end{figure*}

\begin{figure*}[t]
  \centering
  \includegraphics[width=\textwidth]{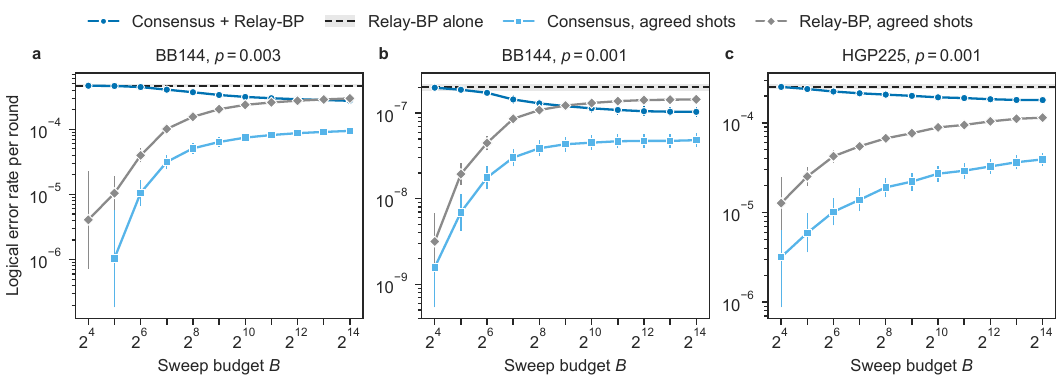}
  \caption{\textbf{Logical error rates on shots that reach agreement.}
  Consensus matching with physical weights, no BP gate and the weak fallback \RN{301}{1}, on the shots of Fig.~\ref{fig:frontier}.
  \textbf{a}--\textbf{c}~Logical error rate per round against the sweep budget $B$ in each setting: Consensus + Relay-BP and Relay-BP alone (dashed line) over all shots, and consensus matching and Relay-BP on the shots that reach agreement.
  Error bars and the gray band are Wilson 95\% intervals; a point is omitted where no logical error was observed.}
  \label{fig:agreement}
\end{figure*}

Each frontier in Fig.~\ref{fig:frontier} selects the Relay-BP setting and the budget $B$ jointly.
To see how consensus matching changes each metric, we now fix the fallback to one of two Relay-BP settings, a weak and fast fallback \RN{301}{1} and a strong and slow fallback \RN{1201}{7}, and add stages in front of each (Fig.~\ref{fig:ladder}); the settings of each stage are listed in Supplementary Table~5 (Supplementary Note~3).

What consensus matching improves depends on the strength of the fallback (Fig.~\ref{fig:ladder}a--c).
Added to the weak fallback, it mainly lowers the logical error rate: at $B=16384$ the logical error rate per round falls by 29--48\%, while the mean decoding time grows by less than a factor of two.
Added to the strong fallback, it mainly saves time: the mean decoding time becomes 1.9--5.4 times shorter, while the logical error rate decreases by at most 15\%.
The weak fallback is already fast but makes errors on some of the shots that reach agreement, which consensus matching corrects, as we show in the next subsection; the strong fallback is accurate but slow, and consensus matching finishes the relatively easy shots that reach agreement much faster.

Figure~\ref{fig:stageflow} follows the shots through the stages at $B=16384$.
Most shots leave consensus matching early by reaching agreement, and with physical weights and no BP gate, more than 90\% of the shots agree within 256 sweeps in every setting; at least 85\% of the shots without agreement also leave before the budget is exhausted, because the decoder detects a repeated state (Fig.~\ref{fig:stageflow}a--c).
The shots finished by consensus matching are fast: with the strong fallback and no BP gate, they are more than 94\% of the shots and take a few milliseconds on average, 6--13 times less than the mean decoding time of Relay-BP alone (Fig.~\ref{fig:stageflow}d--f).
The few shots that reach the fallback are slow for the fallback itself and also carry the sweeps already spent on them; for BB144 at $p=0.003$ and HGP225, they are only a few percent of all shots but account for about 80\% of the mean decoding time, which therefore depends mostly on how many shots reach the fallback.

The stages in front of consensus matching shorten the decoding further.
A BP gate finishes most shots within a few milliseconds, which shortens the mean decoding time by another 6--21\%.
XYZ-BP itself takes tens of milliseconds per run, but with the BP gate in front it is needed on at most 12\% of the shots, so the mean decoding time with XYZ-BP posterior weights stays close to or below that with physical weights.
These weights also bring the gains of consensus matching at a much smaller $B$: half of the shots that reach agreement do so within three sweeps in every setting, against 8--35 sweeps with physical weights, and with the weak fallback, $B=4$ already lowers the logical error rate by 14--23\% relative to the same pipeline without consensus matching, whereas physical weights give no reduction at this budget (Fig.~\ref{fig:ladder}).

The p99.9, in contrast, is set mostly by the fallback (Fig.~\ref{fig:ladder}d--f).
The slowest shots do not reach agreement and still go to the same fallback, so adding consensus matching mostly leaves the p99.9 near that of the fallback alone, and it can even lengthen the tail, as for HGP225 with the weak fallback, where the p99.9 grows about threefold.
The tail shortens only when very few shots reach the fallback, as for BB144 at $p=0.001$ (0.28\% of the shots at $B=16384$), where consensus matching reduces the p99.9 of the strong fallback by 2.5 times (Fig.~\ref{fig:ladder}e).

The contrast between the two fallbacks holds for BB144 at every $p$ from 0.001 to 0.005: adding consensus matching to the weak fallback lowers the logical error rate by 21--51\%, whereas the gain for the strong fallback is small (Supplementary Fig.~4).
With a fixed fallback, consensus matching thus lowers mainly the logical error rate of a weak fallback and the mean decoding time of a strong one, and its full benefit appears in the frontiers, where the fallback is chosen together with it.

\begin{figure*}[t]
  \centering
  \includegraphics[width=\textwidth]{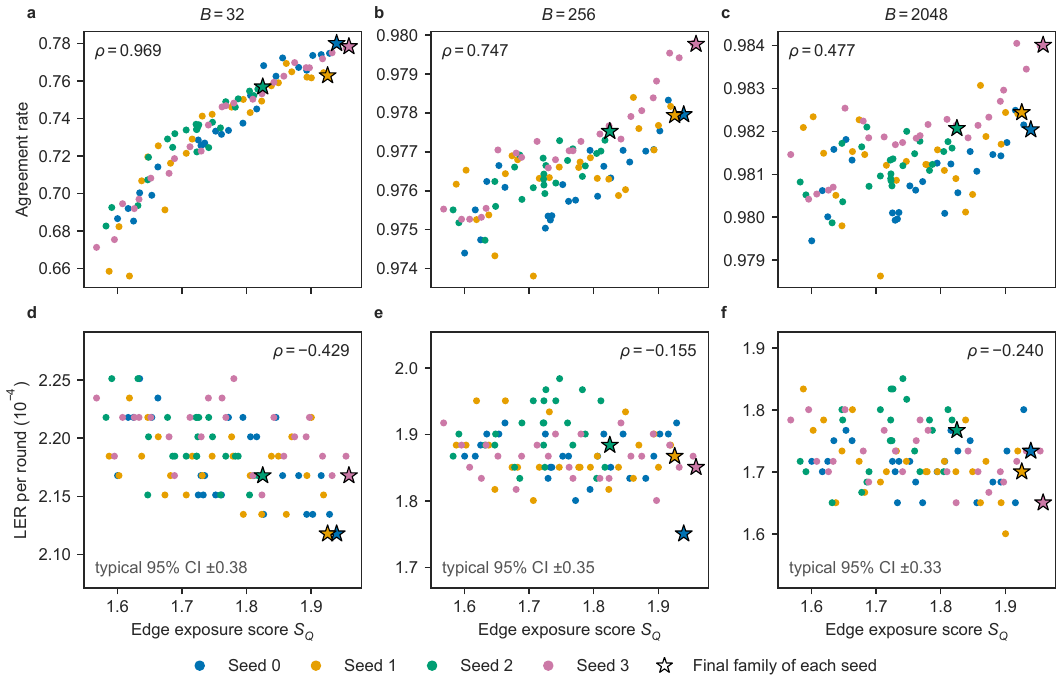}
  \caption{\textbf{Region family score and decoding performance.}
  One hundred HGP225 families with $Q=6$, selected along the descending-$Q$ search paths of four seeds without reference to decoding results (for each seed, 24 families spanning the score range and the final family), decoded with $\qty(\eta,\beta)=\qty(2,2)$ and the weak fallback \RN{301}{1} on 100,000 shots.
  \textbf{a}--\textbf{c}~Agreement rate against the edge exposure score $S_Q$ at $B=32$, 256 and 2048.
  \textbf{d}--\textbf{f}~Logical error rate per round of the same families.
  $\rho$ is the Spearman correlation over the 100 families; stars mark the final family of each seed, and the star of seed 3 is the family used in this work.
  The typical 95\% CI stated in \textbf{d}--\textbf{f} is the median half-width of the Wilson 95\% intervals of the 100 families, in the unit of the vertical axis.}
  \label{fig:score}
\end{figure*}

%% ------------------------------------------------------------------
\subsection{Accuracy on shots that reach agreement}\label{sec:agreement}

We now examine how consensus matching lowers the logical error rate, and whether it merely finishes in advance the easy shots that any decoder corrects.
On shots without agreement, the decoder returns the output of the fallback, so every difference between consensus matching followed by the fallback and Relay-BP alone arises on the shots that reach agreement.
We therefore compare the logical error rates of consensus matching and of Relay-BP on these shots, with physical weights, the weak fallback \RN{301}{1} and no BP gate.

Figure~\ref{fig:agreement} shows that, on the shots that reach agreement, consensus matching has a 2.5--4.2 times lower logical error rate than Relay-BP on the same shots for $B\ge64$ in all three settings.
Consensus matching thus does not simply finish the easy shots first; it also corrects hard shots on which Relay-BP fails, which explains how it lowers the logical error rate of the weak fallback.
Since more than 90\% of the shots already agree at $B=256$ and skip the fallback, reaching agreement quickly within a limited budget is an important property of a family.

Consensus matching can also serve as a post-selection strategy, in which the decoder runs without a fallback and rejects every shot on which the regions do not reach agreement.
For BB144 at $p=0.001$, rejecting 0.6\% of the shots at $B=64$ suppresses the logical error rate per round about tenfold relative to Relay-BP alone with the weak setting (Supplementary Note~4 and Supplementary Fig.~5).
This suppression appears to fall short of those reported for recent post-selection strategies for QLDPC codes~\cite{lee2026efficient,wills2026forced,xie2026simple}, but we did not compare them under identical conditions, and consensus matching may have strengths in other respects, such as the decoding time.

%% ------------------------------------------------------------------
\subsection{Region family score and decoding performance}\label{sec:score}

Lastly, we examine whether the strategy of maximizing the edge exposure score indeed helps enhance the decoding performance, although the score is constructed from intuition without rigorous justification.
For this, we decode 100 HGP225 families with $Q=6$ under identical conditions (100,000 shots and the weak fallback \RN{301}{1}).
The families are taken from the descending-$Q$ search paths of four seeds without reference to decoding results.
See Methods for details on how these families are taken.

Figure~\ref{fig:score} shows that the score strongly correlates with the agreement rate at small budgets: the Spearman correlation between the two is 0.97 at $B=32$ and weakens to 0.48 at $B=2048$.
The correlation between the score and the logical error rate is negative but weaker, and only at $B=32$ does its 95\% interval, from a bootstrap over the shots, exclude zero.
The edge exposure score thus serves as a criterion for families that reach agreement quickly, while an objective that targets the logical error rate at large $B$ remains open.

%% ==================================================================
\section{Discussion}\label{sec:discussion}

In this work, we have shown that consensus matching offers a way to use matching for circuit-level decoding of QLDPC codes.
Placed as a stand-alone stage in front of a fallback decoder, it advanced the runtime--accuracy frontier of Relay-BP alone in all three benchmark settings, reaching the same logical error rates with shorter mean and p99.9 decoding times.

Symmetry matching~\cite{sahay2026matching} and generalized matching~\cite{tan2026matching} build graphlike views from the two-dimensional topological structure of the code, through code symmetries and toric-code sectors, respectively, and combine their MWPM results, and the latter provides analytical guarantees on the correctable distance and on a circuit-level threshold.
Consensus matching differs in two respects: (i) it builds its regions from the graphlike condition and the edge exposure score rather than from such a structure, which makes it applicable to codes that are not two-dimensional topological codes, including HGP225, under general circuit-level noise; and (ii) it runs MWPM on the regions repeatedly, coupling them through dual variables that are updated after every sweep, and requires the copies of shared faults to agree as its stopping condition.
On the other hand, consensus matching comes with no guarantee on the distance or threshold, and we did not compare it directly with these two decoders under the same conditions.

We compared the decoders through their runtime--accuracy frontiers under circuit-level noise, measuring the logical error rate together with the mean and the p99.9 of the decoding time.
The gains over Relay-BP alone arise because most shots reach agreement within the early sweeps and skip the fallback; on these shots, consensus matching takes advantage of the highly efficient sparse blossom implementation of MWPM in PyMatching~\cite{higgott2022pymatching,higgott2025sparse}, while making fewer logical errors than Relay-BP on the same shots.
The stages in front of consensus matching offer further choices: physical weights without a BP gate need no BP run before the fallback, a BP gate shortens the mean decoding time further, and XYZ-BP posterior weights lower the lowest reachable logical error rate and bring the gains at a much smaller budget $B$.

Our approach has several limitations.
(i) The step sizes $\eta$ and $\beta$ and the region family must be prepared for each code in advance.
(ii) The lowest logical error rate depends on the performance of the fallback and of any post-processing, and the gain can vanish for strong fallbacks and at low $p$.
(iii) The regions are not guaranteed to reach agreement, and the shots without agreement are left to the fallback.
(iv) An agreed correction satisfies the syndrome, but it is not guaranteed to be a minimum-weight solution or a logical maximum a posteriori solution.
(v) For a general code, only the lower bound $\ceil{\dmax/2}$ on the family size is known, and the exact minimum is hard to determine; moreover, the edge exposure score is a heuristic, so maximizing it does not guarantee the best decoding performance.

All runtimes in this work refer to CPU software.
Field-programmable gate array (FPGA) implementations have reduced one Relay-BP iteration to tens of nanoseconds in a fully parallel design that needs a large FPGA for one BB144 memory~\cite{maurer2025fpga}, and fitted several GARI decoder cores on one FPGA~\cite{bascones2026gari}; the tail in the number of iterations persists, so a strict bound on the worst-case latency costs logical error rate~\cite{maurya2025fpga}.
MWPM has also been implemented on FPGAs~\cite{wu2025micro,venere2024fpga}, and consensus matching maps naturally onto parallel matching units, because the $Q$ matchings within a sweep are independent and the dual update acts elementwise.
Evaluating its latency and competitiveness on optimized hardware remains future work.

We consider several directions for future work.

\textit{Other codes and noise models.}
The construction of region families and the resulting decoding performance should be examined for other QLDPC codes and for other noise models, such as biased noise.

\textit{Soft output and window decoding.}
Whether a shot reaches agreement, and how closely the copies agree, could serve as soft output, and consensus matching could be combined with sliding-window decoding~\cite{skoric2023parallel}.

\textit{Family objectives for large budgets.}
At large $B$, the edge exposure score no longer tracks the logical error rate, which calls for a family objective that accounts for the accuracy of consensus matching on the shots that reach agreement.

%% ==================================================================
\section{Methods}\label{sec:methods}

\subsection{Circuits and detector error models}\label{sec:circuits}

BB144 is the $\nkd{144}{12}{12}$ bivariate bicycle code of ref.~\cite{bravyi2024high}, and HGP225 is the $\nkd{225}{9}{6}$ hypergraph product code~\cite{tillich2014quantum} of a $[12,3,6]$ classical code with variable degree 3 and check degree 4.
For both codes we generate Z-basis memory circuits with QUITS~\cite{kang2025quits}: 12 rounds of syndrome extraction on 288 physical qubits for BB144, and 6 rounds on 441 physical qubits for HGP225 with the cardinal gate schedule of QUITS.
In both circuits the zeroth round of syndrome extraction and the final measurement of the data qubits are noiseless, and every other operation is subject to the SD6 circuit-level noise model~\cite{gidney2021fault} with physical error rate $p$.
In this model, a one-qubit depolarizing channel of strength $p$ follows every one-qubit gate and every qubit that is idle during a time step, a two-qubit depolarizing channel of strength $p$ follows every two-qubit gate, and a bit flip is applied with probability $p$ before every measurement and after every reset.

The seed code of HGP225 is the $9\times12$ parity-check matrix included in QUITS~\cite{kang2025quits},
\begin{equation}
  h=\begin{pmatrix}
    0&0&1&1&0&1&0&0&0&0&1&0\\
    0&1&0&1&0&0&1&0&0&0&0&1\\
    0&0&0&0&0&0&0&1&1&0&1&1\\
    0&0&0&0&1&0&1&0&0&1&1&0\\
    1&0&0&0&0&1&0&0&0&1&0&1\\
    0&1&1&0&0&0&0&0&1&1&0&0\\
    1&0&0&1&1&0&0&0&1&0&0&0\\
    0&1&0&0&1&1&0&1&0&0&0&0\\
    1&0&1&0&0&0&1&1&0&0&0&0
  \end{pmatrix},
\end{equation}
and the parity-check matrices of HGP225 are~\cite{tillich2014quantum}
\begin{align}
  H_Z&=\qty(h\otimes I_{12}\;\middle|\;I_9\otimes h^{\mathsf T}),\nonumber\\
  H_X&=\qty(I_{12}\otimes h\;\middle|\;h^{\mathsf T}\otimes I_9).
\end{align}
The data qubits are the 144 qubits $(i,b)$ of the left block, with $i,b\in\qty{0,\dots,11}$ and index $12i+b$, and the 81 qubits $(r,c)$ of the right block, with $r,c\in\qty{0,\dots,8}$ and index $144+9r+c$.
The Z check $(r,b)$, with $r\in\qty{0,\dots,8}$ and $b\in\qty{0,\dots,11}$, is row $12r+b$ of $H_Z$; it acts on the four left qubits $(i,b)$ with $h_{ri}=1$ and on the three right qubits $(r,c)$ with $h_{cb}=1$, and therefore has weight 7.
In every detector layer of the circuit, detector $12r+b$ belongs to check $(r,b)$, and Fig.~\ref{fig:families}c is drawn on this $(r,b)$ array.

We obtain the DEM of each circuit with Stim~\cite{gidney2021stim}, which defines the decoding problem $\qty(H,A,p)$ of Results.
Faults with the same detector and observable supports are merged into one fault that occurs when an odd number of them occurs, and a fault with $p_j>1/2$ is flipped in advance and absorbed into the detector and observable frames.
The sizes of the merged Z models are listed in Table~\ref{tab:settings}; the numbers of faults that flip 2, 3, 4, 5 and 6 detectors are 864, 5,328, 864, 864 and 864 for BB144, and 648, 2,736, 2,025, 0 and 2,592 for HGP225.

%% ------------------------------------------------------------------
\subsection{Consensus algorithm}\label{sec:algorithm}

\begin{algorithm}[t]
  \caption{Consensus matching for one syndrome}\label{alg:consensus}
  \begin{algorithmic}[1]
    \Require syndrome $\sigma$, family $\Ufam=\qty{\reg{1},\dots,\reg{Q}}$, weights $w$, step sizes $\eta,\beta$, sweep budget $B$
    \State $\lam{U}{j}\gets0$ and $\ebar{j}\gets\tfrac12$ for every fault $j$ and every $U\in\Vj{j}$ \Comment{no $\beta$ term at $t=1$}
    \For{$t=1,\dots,B$}
      \For{$U\in\Ufam$} \Comment{independent across regions}
        \State $\cst{U}{j}\gets w_j/\abs{\Vj{j}}+\lam{U}{j}+\beta\qty(\tfrac12-\ebar{j})$
        \State $e^{(U)}\gets$ MWPM of $\sigma_U$ with min-pooled costs $\theta_U$
      \EndFor
      \State $\ebar{j}\gets\abs{\Vj{j}}^{-1}\sum_{U\in\Vj{j}}\ecp{U}{j}$ for all $j$
      \If{$\ecp{U}{j}=\ebar{j}$ for all $U$ and $j$}
        \State \Return $\hat e=\bar e$
      \EndIf
      \State $\lam{U}{j}\gets\lam{U}{j}+\eta\qty(\ecp{U}{j}-\ebar{j})$
      \If{the state repeats} \State \Return failure \EndIf
    \EndFor
    \State \Return failure
  \end{algorithmic}
\end{algorithm}

At sweep $t$, region $U$ solves Eq.~\eqref{eq:regional} with the costs of Eq.~\eqref{eq:cost}, in which the copies of a fault together carry its weight $w_j$ and the $\beta$ term is absent at $t=1$ (Algorithm~\ref{alg:consensus}).
For a binary variable $e$, $\beta\qty(\tfrac12-\ebar{j})e=\tfrac{\beta}{2}\qty(e-\ebar{j})^2-\tfrac{\beta}{2}\ebar{j}^{\,2}$, so up to a constant the $\beta$ term is the proximal term of progressive hedging~\cite{rockafellar1991scenarios}, which penalizes the distance of each copy from the current average.

Several faults can flip the same one or two detectors of a region; we call them parallel in that region.
Their contribution to the local syndrome depends only on the parity of the number of selected faults, so the cheapest selection with a given parity selects every parallel fault with negative cost and, if the other parity is required, toggles the fault with the smallest $\abs{\theta}$.
We therefore replace each class of parallel faults by a single edge with weight $\min\abs{\theta}$ (min pooling), correct the local syndrome by the parity of the negative-cost faults, and solve MWPM on the resulting graph, whose weights are nonnegative; lifting each matched edge back to the fault with the smallest $\abs{\theta}$ in its class solves Eq.~\eqref{eq:regional} exactly.

The dual update in Eq.~\eqref{eq:dual} keeps $\sum_{U\in\Vj{j}}\lam{U}{j}=0$ for every fault, because the deviations of the copies from their average sum to zero.
Agreement already gives $H\hat e=\sigma$: every detector lies in some region $U$, every fault that flips it has a copy in $U$, and the copies in $U$ satisfy $H_U e^{(U)}=\sigma_U$.
If the state of the iteration repeats, or if $B$ sweeps have been used, the decoding ends without agreement.

Two techniques reduce the cost of the sweeps.
The first is cycle detection: a sweep is a deterministic function of the multipliers and the copy averages, so a decoding that returns to an earlier state without agreement never reaches agreement.
We detect such repetitions with Brent's cycle detection~\cite{brent1980improved}, which stores only one state at a time, and regard two states as equal when all multipliers and copy averages coincide within an absolute tolerance of $10^{-10}$; because of this tolerance, a decoding that would reach agreement later can occasionally be ended.

The second is warm matching: since only a few edge weights and syndrome bits of a region change between consecutive sweeps, the matching solver keeps its state from the previous sweep and recomputes only the parts of the matching affected by the changes.
The resulting matching has the same total weight as one computed from scratch but can be a different matching of equal weight, which can change the later sweeps, so the matching state is included in the state compared by cycle detection.
The solver starts from scratch when more than 64 edges change or when a weight changes from zero to a positive value.

Agreement alone does not show that $\hat e$ solves Eq.~\eqref{eq:mwe}.
The multipliers give a lower bound on the minimum weight, and the difference between the weight of the agreed correction and this bound, which we call the certification gap, certifies a minimum-weight solution when it vanishes.
For BB144 at $p=0.003$ no shot was certified in this way, but the gap is a strong predictor of the logical errors among the shots that reach agreement (Supplementary Note~5 and Supplementary Fig.~6).

A fault that flips no detector has no copy in any region and is included in $\hat e$ only if $w_j<0$.
The regional solver can be replaced by any decoder for graphlike models, but we use exact MWPM throughout this work.

%% ------------------------------------------------------------------
\subsection{Decoding pipeline and benchmark settings}\label{sec:pipeline}

Combining the settings below gives 30 configurations of Relay-BP alone, $30\times15=450$ configurations of the + Consensus family, and $450\times6=2{,}700$ configurations of each of the two families with a BP gate (Fig.~\ref{fig:frontier}).

The BP gate runs the min-sum BP of the Relay-BP implementation~\cite{muller2025relay} on the Z model and returns its solution if BP converges, that is, if its hard decision satisfies the syndrome.
We use six gate settings: at most $n_{\mathrm{gate}}=20$, 40 or 80 iterations, each without memory ($\gamma_{\mathrm{gate}}=0$) or with memory strength $\gamma_{\mathrm{gate}}=0.125$ for BB144 and $\gamma_{\mathrm{gate}}=0.05$ for HGP225.
If the gate does not converge, XYZ-BP runs BP on the joint XYZ model for at most 40 iterations with $\gamma_0=0.125$ for BB144 and $\gamma_0=0.05$ for HGP225, and we write $q_i$ for the posterior probability of fault $i$ of the joint model after the last iteration.
To transfer the posteriors to the Z model, whose detectors are a subset of those of the joint model, we keep for each fault $i$ of the joint model the detectors of this subset and the observables that it flips.
If none remains, the fault is dropped; otherwise exactly one fault $j$ of the Z model flips the same detectors and observables, and we put $i$ into the set $G_j$.
Each Z-model fault $j$ receives $u_j=\min\qty(\sum_{i\in G_j}q_i,1)$, and consensus matching uses the weights $w_j=-\log\max\qty(u_j,10^{-15})$, where the lower bound on $u_j$ keeps the weights finite; this rule follows belief-matching~\cite{higgott2023improved}.

Consensus matching runs Algorithm~\ref{alg:consensus} with $\qty(\eta,\beta)=\qty(2,2.83)$ for BB144 and $\qty(2,2)$ for HGP225 (see Selection of $(\eta,\beta)$), and with the 15 sweep budgets $B\in\qty{1,2,4,\dots,16384}$.

The fallback decoder is Relay-BP~\cite{muller2025relay}, which runs 80 initial iterations followed by legs of 60 iterations; $R$ is the maximum number of legs, and $S$ is the number of converged solutions collected before stopping, of which the one with the lowest weight is returned.
We use the 30 combinations of $R\in\qty{64,128,301,601,1201}$ and $S\in\qty{1,2,3,5,7,9}$.
The memory strength of the initial iterations and the interval from which later legs draw their memory strengths uniformly are $\gamma_0=0.125$ and $[-0.24,0.66]$ for BB144, and $\gamma_0=0.05$ and $[-0.287,0.627]$ for HGP225.
We chose the HGP225 values with the procedure published in the GitHub repository of Relay-BP~\cite{muller2025relay}, a sweep over $\gamma_0$ followed by an optimization of the interval (Supplementary Note~6 and Supplementary Fig.~7).

Figures~\ref{fig:ladder} and~\ref{fig:stageflow} use one representative setting of each stage, which is listed together with its selection rule in Supplementary Table~5 (Supplementary Note~3).

The BP30+OSD-CS10 baseline~\cite{roffe2020decoding} runs min-sum BP with at most 30 iterations, scaling factor 0.625 and a parallel schedule, followed by OSD-CS of order 10 when BP does not converge, on the Z model of each code.
For beam search~\cite{ye2025beam} we apply the public implementation with the three settings of the original paper to the Z model of BB144: beam widths 8, 32 and 64 (the last only at $p=0.003$), with at most 230, 340 and 640 BP iterations in total, each returning a single solution.

Shots are sampled from the noisy circuits, not from the DEM, with Stim~\cite{gidney2021stim}.
A shot counts as a logical error if the prediction of any logical observable differs from its sampled value.
When Relay-BP finds no converged solution, its output does not satisfy the syndrome; it is judged by the same criterion and is not counted as a failure by itself.

In each benchmark setting, Relay-BP alone and the physical-weight families (ii) and (iii) are evaluated on one common set of shots, on which all their configurations reach the error target, and the XYZ-BP posterior family (iv) on its own set.
For BB144 at $p=0.003$, the two sets share their first 119,989 shots, and the later shots of the physical-weight group were sampled with a different seed sequence.

%% ------------------------------------------------------------------
\subsection{Region family score and detector orbits}\label{sec:generation}

We write $\partial j=\qty{i: H_{ij}=1}$ for the detectors flipped by fault $j$, so that the degree of fault $j$ in a region $U\subseteq[M]$ is $k_j(U)=\abs{\partial j\cap U}$.
Both generators produce ordered families $\qty(\reg{1},\dots,\reg{Q})$ of distinct nonempty regions that satisfy Eq.~\eqref{eq:family}.
Since a region contains at most two detectors of each fault, covering the detectors of fault $j$ requires at least $\ceil{\abs{\partial j}/2}$ regions, which gives $Q\ge\ceil{\dmax/2}$ with $\dmax=\max_j\abs{\partial j}$.

If $\kD>\kO\ge0$ and $\kTwo\ge\kOne\ge0$, the score of Eq.~\eqref{eq:score} increases whenever a detector is added to a region without breaking the graphlike condition.
The size term then grows by $\kD/M$, the overlap term grows by at most $\kO/M$ owing to the harmonic normalization, and the exposure term does not decrease, so $\Delta S_Q\ge\qty(\kD-\kO)/M>0$.
The overlap term depends on the order of the regions; the staged MILP scores a family in its selection order, and the descending-$Q$ search optimizes the order as well.
The score depends on $p$ only through the normalized fault probabilities $\pi_j$, and under SD6 every fault probability is proportional to $p$ to first order, so a family that maximizes the score at one small value of $p$ remains nearly optimal at the others; for BB144, the $\pi_j$ at $p=0.001$ and $0.003$ differ by at most 0.62\%.

The generators search over a partition $\mathcal{O}$ of the detectors into orbits, and every region is a union of orbits; $o(v)$ denotes the orbit of detector $v$, and $\mu_{jo}=\abs{\partial j\cap o}$.
For a circuit that repeats the same syndrome extraction round $r$ times, the detectors form layers $\ell=0,\dots,r+1$, of which $\ell=1,\dots,r$ are the bulk layers.
We choose a period of $\tau$ rounds and merge the detectors of each check in the bulk layers $\ell$ and $\ell'$ with $\ell\equiv\ell'\pmod{\tau}$ into one orbit, and each detector of the first and last layers forms its own orbit.
The period must leave at most two detectors of every fault in each orbit, since an orbit with more could not belong to any region.
We use $\tau=1$ for both codes, which gives 216 orbits for BB144 (72 bulk orbits of 12 detectors and 144 single detectors) and 324 for HGP225 (108 bulk orbits of 6 detectors and 216 single detectors).

%% ------------------------------------------------------------------
\subsection{Staged MILP}\label{sec:milp}

Stage $t$ fixes the earlier regions $\reg{1},\dots,\reg{t-1}$ and maximizes $S_t\qty(\reg{1},\dots,\reg{t})$ over $\reg{t}$.
The variables are the orbit selections $z_o\in\qty{0,1}$ and the fault states $y_{j,1},y_{j,2}\in[0,1]$.
With $r_v=\abs{\qty{b<t: v\in\reg{b}}}$, the stage problem is
\begin{align}
  \max_{z,\,y}\quad & \sum_{o}z_o\sum_{v\in o}\qty(\frac{\kD}{M}-\frac{\kO\,r_v}{M\,h_t\,(t-1)}) \nonumber\\
  & +\sum_{j}\pi_j\qty(\kTwo y_{j,2}+\kOne y_{j,1})
  \label{eq:milp}\\
  \text{subject to}\quad & \textstyle\sum_{o}\mu_{jo}z_o=y_{j,1}+2y_{j,2},\quad y_{j,1}+y_{j,2}\le1, \nonumber\\
  & z_o\le y_{j,1}+y_{j,2}\quad\text{for } o \text{ with } \mu_{jo}>0, \nonumber\\
  & \textstyle\sum_{o}z_o\ge1, \nonumber\\
  & \textstyle\sum_{o\subseteq\reg{b}}\qty(1-z_o)+\sum_{o\not\subseteq\reg{b}}z_o\ge1\quad\text{for } b<t, \nonumber
\end{align}
where the $r_v$ term is absent at $t=1$.
The objective equals $S_t$ minus a constant that depends only on the earlier regions.

For integer $z$, the first two lines of constraints force $y_{j,q}=\mathbf{1}\qty[k_j(\reg{t})=q]$ and $k_j(\reg{t})\le2$.
If $k_j=0$, the equality gives $y_{j,1}=y_{j,2}=0$; if $k_j\ge1$, some orbit with $\mu_{jo}>0$ has $z_o=1$, so $y_{j,1}+y_{j,2}=1$ and $y_{j,2}=k_j-1\in\qty{0,1}$.
The variables $y$ can therefore be continuous, and an optimum of Eq.~\eqref{eq:milp} maximizes $S_t$ over all regions that keep the family graphlike.
The last two lines make $\reg{t}$ nonempty and, through no-good constraints, different from every earlier region.

Each stage is solved to a relative gap of zero, so only certified optima are accepted, and the procedure stops at the first $t$ with $\bigcup_{a\le t}\reg{a}=[M]$, which sets $Q=t$ (Fig.~\ref{fig:families}a).
Each stage is optimal only conditionally on the earlier regions, so the procedure guarantees neither the maximum of $S_Q$ over all families nor the minimum $Q$; $Q$ is certified minimal only when it reaches the lower bound $\ceil{\dmax/2}$.

\subsubsection*{Implementation and runs}

We solve each stage problem with the HiGHS solver~\cite{huangfu2018parallelizing} through SciPy, with presolve, a single thread and a relative gap of zero, and we run each stage in a separate process with its own time limit.
For BB144, the three stages with 216 orbits took 968, 292 and 539\,s, and the whole run took 1,815\,s including input validation and checkpointing.
Each check belongs to six weight-6 faults in its layer, and each of these faults can place at most two of its checks in one region.
Double counting then shows that the set $C$ of checks that one region contains in a layer satisfies $6\abs{C}\le2\times72$, that is, $\abs{C}\le24$, and all three classes of the BB144 family attain this bound.

For HGP225, the staged MILP did not certify even its first stage: with 324 orbits, the relative gap was 56.4\% when the four-hour time limit was reached.
We attribute this to a loose linear-programming relaxation: whereas BB144 has an integer selection, the 24-check class, that contains exactly two checks of every bulk weight-6 fault, the only such selection for HGP225 is the fractional one that contains every bulk check with weight $1/3$, and the relaxation exploits it to collect a large ordinary-edge reward.

%% ------------------------------------------------------------------
\subsection{Descending-\texorpdfstring{$Q$}{Q} structural search}\label{sec:descending}

The descending-$Q$ search approximates, by local search, the problem of first minimizing $Q$ over graphlike families and then maximizing $S_Q$ at that $Q$ (Fig.~\ref{fig:families}a).
A state is an ordered list of regions, each a union of orbits, and every move keeps $k_j(\reg{a})\le2$.
The greedy initialization adds regions one at a time until every detector is covered, choosing each region among randomized candidates that each contain at least one uncovered orbit.
The repair step removes one region, takes the uncovered orbits and a few randomly chosen others out of all regions, and puts each of them back into one region by a backtracking search under the graphlike condition, keeping the successful attempt with the highest $S_{Q-1}$.
At every $Q$, the refinement runs simulated annealing on $S_Q$ and then optimizes the order of the regions.
The search stops when $Q$ reaches the lower bound $\ceil{\dmax/2}$, where $Q$ is certified minimal, or when every repair attempt fails.
The precise rules of each step, the search budgets and the construction of the random streams are given in Supplementary Note~7 and Supplementary Algorithms~1--4.

\subsubsection*{Implementation and runs}

All randomness derives from one seed, so each run is deterministic given its seed.
We run seeds 0--3 and select the family with the highest $S_Q$ at the smallest $Q$, breaking ties by the smaller seed.
For HGP225 all 32,768 repair attempts to reach $Q=5$ failed, so the search stopped at $Q=6$ and the minimality of $Q$ is not certified.

For BB144, running the search with the same inputs and score coefficients and seeds 0, 1 and 2 reaches the lower bound $Q=3$ already at greedy initialization, in 1.2\,s per run.
All three families coincide with the staged MILP family up to one common lattice translation across all layers and a permutation of the regions, and their scores are identical.

\subsubsection*{Families for the score comparison}

The 100 families of Fig.~\ref{fig:score} are taken from the HGP225 searches with seeds 0--3.
We rerun each search with the same inputs and record every candidate family with $Q=6$ that it generates, about 50,000 per seed and 199,004 in total.
For each seed, we divide the range of $S_6$ over its candidates into 24 intervals of equal width and draw one candidate uniformly at random from each interval; an empty interval instead receives the unused candidate whose score is closest to a random point of that interval.
Together with the final family of each seed, this gives 25 families per seed and 100 distinct families in total, with $S_6$ between 1.568 and 1.958.
The selection uses only the scores and no decoding result.

%% ------------------------------------------------------------------
\subsection{Selection of \texorpdfstring{$(\eta,\beta)$}{(eta, beta)}}\label{sec:etabeta}

We select $\qty(\eta,\beta)$ by a grid search that decodes the same 100,000 shots at every grid point with physical weights, no BP gate, $B=2048$ and the fallback \RN{301}{1}, and we choose the point with the fewest logical errors.
This selects $\qty(\eta,\beta)=\qty(2,2.83)$ for BB144 with the $Q=3$ family at $p=0.003$, which we use at every $p$, and $\qty(2,2)$ for HGP225 with the $Q=6$ family at $p=0.001$.
The grid, the tie-breaking rule and the result at each grid point are given in Supplementary Fig.~8 (Supplementary Note~8).

%% ------------------------------------------------------------------
\subsection{Runtime measurement}\label{sec:runtime}

We measure the decoding time per shot on a single thread of an Apple M4 processor for 100,000 shots, excluding compilation and warm-up shots, and report its mean and 99.9th percentile (p99.9).
The time per shot is the sum of the component times measured on the same shot; for configurations with a BP gate, it is the gate time plus, on shots where the gate does not converge, the time of the later stages.
For the XYZ-BP posterior path, we separately measure on the same shots the overhead of passing each shot to the BP gate and its result on to the later stages, take the median of three repetitions, and include it in this sum.
For the external baselines we time the entire decoder call on the same runtime shots.

%% ------------------------------------------------------------------
\subsection{Implementation}\label{sec:implementation}

The decoder consists of a Rust core, a fork of PyMatching~\cite{higgott2022pymatching} connected through cxx, and a Python interface, and it will be made publicly available in Ref.~\cite{lee2026consensusmatching}.
The Rust core calls the PyMatching fork, which implements sparse blossom~\cite{higgott2025sparse}, to solve the regional matching problems.
The implementation includes several optimizations that leave the output unchanged, such as recomputing the costs, the pooled edge weights and the agreement check only for the faults whose copies changed or disagree, and sharing the BP prefix between the BP gate and the first stage of Relay-BP.

%% ------------------------------------------------------------------
\subsection{Use of AI tools}\label{sec:aiusage}

The core ideas of this work originate from the authors.
Large language models of the OpenAI GPT series (GPT-5.5, GPT-5.6 Sol and GPT-6 Astra) and of the Anthropic Claude series (Claude Fable 5, Fable 5.1, Fable 5.2 and Opus 5.5) were used mainly for developing and debugging code, for numerical analysis, for optimizing the algorithms and their implementations, and for assisting with the writing of the manuscript (drafting, editing and reviewing).
The authors fully reviewed and edited the manuscript and take responsibility for its content.

%% ==================================================================
\section*{Data availability}
The data that support the findings of this study are being prepared for public release.
This statement will be updated once the data are released.

\section*{Code availability}
% Before submission: state the license and add a DOI of the released version (e.g. Zenodo), as the journal policy asks.
The source code of the consensus matching decoder is being prepared for public release at \url{https://github.com/seokhyung-lee/consensus-matching}~\cite{lee2026consensusmatching}.
This statement will be updated once the code is released.

\section*{Acknowledgements}
This work was supported by LG Electronics Inc.\ under Project No.~C2026806851.
S.-H.L.\ was supported by the National Research Foundation of Korea (NRF) grant (RS-2026-25624201, RS-2026-25612364, RS-2026-25476454) funded by the Ministry of Science and ICT (MSIT) of the Korean government.

\section*{Author contributions}
S.-H.L. conceived the study, developed the decoder and its software, performed the numerical simulations, analyzed the results and wrote the manuscript.
J.L., J.H. and B.A. contributed to the study through extensive discussions and provided feedback on and revisions to the manuscript.

\section*{Competing interests}
% Before submission: update the status, confirm the applicants, and agree on this wording with LG Electronics (contract Art. 9.10).
The authors declare the following competing interests.
This work was supported by LG Electronics Inc.\ through a research contract.
J.L., J.H. and B.A. are employees of LG Electronics Inc.
All authors are inventors on patent applications by LG Electronics Inc.\ and Research \& Business Foundation Sungkyunkwan University that cover the consensus matching decoder and the generation of region families described in this work (Korean patent application Nos.~10-2026-0234552 and 10-2026-0233106, respectively; status: pending).

\bibliography{references}

@article{bravyi2024high,
  title         = {High-threshold and low-overhead fault-tolerant quantum memory},
  author        = {Bravyi, Sergey and Cross, Andrew W. and Gambetta, Jay M. and Maslov, Dmitri and Rall, Patrick and Yoder, Theodore J.},
  journal       = {Nature},
  volume        = {627},
  number        = {8005},
  pages         = {778--782},
  year          = {2024},
  doi           = {10.1038/s41586-024-07107-7}
}

@article{tillich2014quantum,
  title         = {Quantum {LDPC} Codes With Positive Rate and Minimum Distance Proportional to the Square Root of the Blocklength},
  author        = {Tillich, Jean-Pierre and Z{\'e}mor, Gilles},
  journal       = {IEEE Transactions on Information Theory},
  volume        = {60},
  number        = {2},
  pages         = {1193--1202},
  year          = {2014},
  doi           = {10.1109/TIT.2013.2292061}
}

@article{breuckmann2021quantum,
  title         = {Quantum Low-Density Parity-Check Codes},
  author        = {Breuckmann, Nikolas P. and Eberhardt, Jens Niklas},
  journal       = {PRX Quantum},
  volume        = {2},
  number        = {4},
  pages         = {040101},
  year          = {2021},
  doi           = {10.1103/PRXQuantum.2.040101}
}

@article{gottesman2014fault,
  title         = {Fault-tolerant quantum computation with constant overhead},
  author        = {Gottesman, Daniel},
  journal       = {Quantum Information and Computation},
  volume        = {14},
  number        = {15--16},
  pages         = {1338--1371},
  year          = {2014},
  doi           = {10.26421/QIC14.15-16-5}
}

@article{xu2024constant,
  title         = {Constant-overhead fault-tolerant quantum computation with reconfigurable atom arrays},
  author        = {Xu, Qian and Bonilla Ataides, J. Pablo and Pattison, Christopher A. and Raveendran, Nithin and Bluvstein, Dolev and Wurtz, Jonathan and Vasi{\'c}, Bane and Lukin, Mikhail D. and Jiang, Liang and Zhou, Hengyun},
  journal       = {Nature Physics},
  volume        = {20},
  number        = {7},
  pages         = {1084--1090},
  year          = {2024},
  doi           = {10.1038/s41567-024-02479-z}
}

@article{terhal2015quantum,
  title         = {Quantum error correction for quantum memories},
  author        = {Terhal, Barbara M.},
  journal       = {Reviews of Modern Physics},
  volume        = {87},
  number        = {2},
  pages         = {307--346},
  year          = {2015},
  doi           = {10.1103/RevModPhys.87.307}
}

@article{dennis2002topological,
  title         = {Topological quantum memory},
  author        = {Dennis, Eric and Kitaev, Alexei and Landahl, Andrew and Preskill, John},
  journal       = {Journal of Mathematical Physics},
  volume        = {43},
  number        = {9},
  pages         = {4452--4505},
  year          = {2002},
  doi           = {10.1063/1.1499754}
}

@article{gidney2021fault,
  title         = {A Fault-Tolerant Honeycomb Memory},
  author        = {Gidney, Craig and Newman, Michael and Fowler, Austin and Broughton, Michael},
  journal       = {Quantum},
  volume        = {5},
  pages         = {605},
  year          = {2021},
  doi           = {10.22331/q-2021-12-20-605}
}

@article{gidney2021stim,
  title         = {{Stim}: a fast stabilizer circuit simulator},
  author        = {Gidney, Craig},
  journal       = {Quantum},
  volume        = {5},
  pages         = {497},
  year          = {2021},
  doi           = {10.22331/q-2021-07-06-497}
}

@article{kang2025quits,
  title         = {{QUITS}: {A} modular {Qldpc} code {circUIT} {Simulator}},
  author        = {Kang, Mingyu and Lin, Yingjia and Yao, Hanwen and G{\"o}kduman, Mert and Meinking, Arianna and Brown, Kenneth R.},
  journal       = {Quantum},
  volume        = {9},
  pages         = {1931},
  year          = {2025},
  doi           = {10.22331/q-2025-12-05-1931}
}

@article{edmonds1965paths,
  title         = {Paths, Trees, and Flowers},
  author        = {Edmonds, Jack},
  journal       = {Canadian Journal of Mathematics},
  volume        = {17},
  pages         = {449--467},
  year          = {1965},
  doi           = {10.4153/CJM-1965-045-4}
}

@article{higgott2022pymatching,
  title         = {{PyMatching}: A {Python} Package for Decoding Quantum Codes with Minimum-Weight Perfect Matching},
  author        = {Higgott, Oscar},
  journal       = {ACM Transactions on Quantum Computing},
  volume        = {3},
  number        = {3},
  pages         = {16},
  year          = {2022},
  doi           = {10.1145/3505637}
}

@article{higgott2025sparse,
  title         = {{Sparse Blossom}: correcting a million errors per core second with minimum-weight matching},
  author        = {Higgott, Oscar and Gidney, Craig},
  journal       = {Quantum},
  volume        = {9},
  pages         = {1600},
  year          = {2025},
  doi           = {10.22331/q-2025-01-20-1600}
}

@article{higgott2023improved,
  title         = {Improved Decoding of Circuit Noise and Fragile Boundaries of Tailored Surface Codes},
  author        = {Higgott, Oscar and Bohdanowicz, Thomas C. and Kubica, Aleksander and Flammia, Steven T. and Campbell, Earl T.},
  journal       = {Physical Review X},
  volume        = {13},
  number        = {3},
  pages         = {031007},
  year          = {2023},
  doi           = {10.1103/PhysRevX.13.031007}
}

@misc{fowler2013optimal,
  title         = {Optimal complexity correction of correlated errors in the surface code},
  author        = {Fowler, Austin G.},
  year          = {2013},
  eprint        = {1310.0863},
  archivePrefix = {arXiv},
  primaryClass  = {quant-ph}
}

@article{delfosse2014decoding,
  title         = {Decoding color codes by projection onto surface codes},
  author        = {Delfosse, Nicolas},
  journal       = {Physical Review A},
  volume        = {89},
  number        = {1},
  pages         = {012317},
  year          = {2014},
  doi           = {10.1103/PhysRevA.89.012317}
}

@article{kubica2023efficient,
  title         = {Efficient color code decoders in $d\geq 2$ dimensions from toric code decoders},
  author        = {Kubica, Aleksander and Delfosse, Nicolas},
  journal       = {Quantum},
  volume        = {7},
  pages         = {929},
  year          = {2023},
  doi           = {10.22331/q-2023-02-21-929}
}

@article{sahay2022decoder,
  title         = {Decoder for the Triangular Color Code by Matching on a {M{\"o}bius} Strip},
  author        = {Sahay, Kaavya and Brown, Benjamin J.},
  journal       = {PRX Quantum},
  volume        = {3},
  number        = {1},
  pages         = {010310},
  year          = {2022},
  doi           = {10.1103/PRXQuantum.3.010310}
}

@misc{gidney2023new,
  title         = {New circuits and an open source decoder for the color code},
  author        = {Gidney, Craig and Jones, Cody},
  year          = {2023},
  eprint        = {2312.08813},
  archivePrefix = {arXiv},
  primaryClass  = {quant-ph}
}

@article{lee2025color,
  title         = {Color code decoder with improved scaling for correcting circuit-level noise},
  author        = {Lee, Seok-Hyung and Li, Andrew and Bartlett, Stephen D.},
  journal       = {Quantum},
  volume        = {9},
  pages         = {1609},
  year          = {2025},
  doi           = {10.22331/q-2025-01-27-1609}
}

@misc{sahay2026matching,
  title         = {A matching decoder for bivariate bicycle codes},
  author        = {Sahay, Kaavya and Williamson, Dominic J. and Brown, Benjamin J.},
  year          = {2026},
  eprint        = {2602.22770},
  archivePrefix = {arXiv},
  primaryClass  = {quant-ph}
}

@misc{tan2026matching,
  title         = {Generalized matching decoders for {2D} topological translationally-invariant codes},
  author        = {Tan, Shi Jie Samuel and Gill, Ian and Huang, Eric and Liu, Pengyu and Zhao, Chen and Dehghani, Hossein and Kubica, Aleksander and Zhou, Hengyun and Dua, Arpit},
  year          = {2026},
  eprint        = {2603.05402},
  archivePrefix = {arXiv},
  primaryClass  = {quant-ph}
}

@misc{tian2025irmwpm,
  title         = {Enhancing Fault-Tolerant Surface Code Decoding with Iterative Lattice Reweighting},
  author        = {Tian, Yi and Zheng, Y. and Wang, Xiaoting and Lai, Ching-Yi},
  year          = {2025},
  eprint        = {2509.06756},
  archivePrefix = {arXiv},
  primaryClass  = {quant-ph}
}

@article{shutty2026harmony,
  title         = {Efficient Near-Optimal Decoding of the Surface Code through Ensembling},
  author        = {Shutty, Noah and Newman, Michael and Villalonga, Benjamin},
  journal       = {Physical Review Letters},
  volume        = {136},
  number        = {7},
  pages         = {070603},
  year          = {2026},
  doi           = {10.1103/77j6-32xx}
}

@misc{jones2024libra,
  title         = {Improved accuracy for decoding surface codes with matching synthesis},
  author        = {Jones, Cody},
  year          = {2024},
  eprint        = {2408.12135},
  archivePrefix = {arXiv},
  primaryClass  = {quant-ph}
}

@article{poulin2008iterative,
  title         = {On the iterative decoding of sparse quantum codes},
  author        = {Poulin, David and Chung, Yeojin},
  journal       = {Quantum Information and Computation},
  volume        = {8},
  number        = {10},
  pages         = {987--1000},
  year          = {2008},
  doi           = {10.26421/QIC8.10-8}
}

@article{raveendran2021trapping,
  title         = {Trapping Sets of Quantum {LDPC} Codes},
  author        = {Raveendran, Nithin and Vasi{\'c}, Bane},
  journal       = {Quantum},
  volume        = {5},
  pages         = {562},
  year          = {2021},
  doi           = {10.22331/q-2021-10-14-562}
}

@article{panteleev2021degenerate,
  title         = {Degenerate Quantum {LDPC} Codes With Good Finite Length Performance},
  author        = {Panteleev, Pavel and Kalachev, Gleb},
  journal       = {Quantum},
  volume        = {5},
  pages         = {585},
  year          = {2021},
  doi           = {10.22331/q-2021-11-22-585}
}

@article{roffe2020decoding,
  title         = {Decoding across the quantum low-density parity-check code landscape},
  author        = {Roffe, Joschka and White, David R. and Burton, Simon and Campbell, Earl},
  journal       = {Physical Review Research},
  volume        = {2},
  number        = {4},
  pages         = {043423},
  year          = {2020},
  doi           = {10.1103/PhysRevResearch.2.043423}
}

@misc{muller2025relay,
  title         = {Improved belief propagation is sufficient for real-time decoding of quantum memory},
  author        = {M{\"u}ller, Tristan and Alexander, Thomas and Beverland, Michael E. and B{\"u}hler, Markus and Johnson, Blake R. and Maurer, Thilo and Vandeth, Drew},
  year          = {2025},
  eprint        = {2506.01779},
  archivePrefix = {arXiv},
  primaryClass  = {quant-ph}
}

@misc{maurer2025fpga,
  title         = {Real-time decoding of the gross code memory with {FPGAs}},
  author        = {Maurer, Thilo and B{\"u}hler, Markus and Kr{\"o}ner, Michael and Haverkamp, Frank and M{\"u}ller, Tristan and Vandeth, Drew and Johnson, Blake R.},
  year          = {2025},
  eprint        = {2510.21600},
  archivePrefix = {arXiv},
  primaryClass  = {quant-ph}
}

@misc{maurya2025fpga,
  title         = {{FPGA}-tailored algorithms for real-time decoding of quantum {LDPC} codes},
  author        = {Maurya, Satvik and Maurer, Thilo and B{\"u}hler, Markus and Vandeth, Drew and Beverland, Michael E.},
  year          = {2025},
  eprint        = {2511.21660},
  archivePrefix = {arXiv},
  primaryClass  = {quant-ph}
}

@misc{bascones2026gari,
  title         = {A Scalable {FPGA} Architecture for Real-Time Decoding of Quantum {LDPC} Codes Using {GARI}},
  author        = {B{\'a}scones, Daniel and Maan, Arshpreet Singh and Savin, Valentin and Garcia-Herrero, Francisco},
  year          = {2026},
  eprint        = {2605.01035},
  archivePrefix = {arXiv},
  primaryClass  = {quant-ph}
}

@misc{wolanski2025ambiguity,
  title         = {Ambiguity Clustering: an accurate and efficient decoder for {qLDPC} codes},
  author        = {Wolanski, Stasiu and Barber, Ben},
  year          = {2024},
  eprint        = {2406.14527},
  archivePrefix = {arXiv},
  primaryClass  = {quant-ph}
}

@article{ye2025beam,
  title         = {Beam Search Decoder for Quantum Low-Density Parity-Check Codes},
  author        = {Ye, Min and Wecker, Dave and Delfosse, Nicolas},
  journal       = {PRX Quantum},
  volume        = {7},
  number        = {3},
  pages         = {033002},
  year          = {2026},
  doi           = {10.1103/6k5x-ztqt}
}

@article{hillmann2025localized,
  title         = {Localized statistics decoding for quantum low-density parity-check codes},
  author        = {Hillmann, Timo and Berent, Lucas and Quintavalle, Armanda O. and Eisert, Jens and Wille, Robert and Roffe, Joschka},
  journal       = {Nature Communications},
  volume        = {16},
  number        = {1},
  pages         = {8214},
  year          = {2025},
  doi           = {10.1038/s41467-025-63214-7}
}

@article{maan2026gari,
  title         = {Decoding correlated errors in quantum {LDPC} codes},
  author        = {Maan, Arshpreet Singh and Garcia Herrero, Francisco Miguel and Paler, Alexandru and Savin, Valentin},
  journal       = {Nature Communications},
  volume        = {17},
  number        = {1},
  pages         = {3965},
  year          = {2026},
  doi           = {10.1038/s41467-026-70556-3}
}

@article{lee2026efficient,
  title         = {Efficient post-selection for general quantum {LDPC} codes},
  author        = {Lee, Seok-Hyung and English, Lucas H. and Bartlett, Stephen D.},
  journal       = {npj Quantum Information},
  volume        = {12},
  number        = {1},
  pages         = {96},
  year          = {2026},
  doi           = {10.1038/s41534-026-01242-x}
}

@misc{wills2026forced,
  title         = {Forced gap post-selection for quantum {LDPC} codes and their operations},
  author        = {Wills, Adam and Yoder, Theodore J. and Chuang, Isaac},
  year          = {2026},
  eprint        = {2605.20346},
  archivePrefix = {arXiv},
  primaryClass  = {quant-ph}
}

@article{xie2026simple,
  title         = {Simple, efficient, and generic postselection decoding for {qLDPC} codes},
  author        = {Xie, Haipeng and Yoshioka, Nobuyuki and Tsubouchi, Kento and Li, Ying},
  journal       = {Physical Review Letters},
  volume        = {137},
  pages         = {110601},
  year          = {2026},
  doi           = {10.1103/sv11-f78l}
}

@misc{toshio2025decoder,
  title         = {Decoder Switching: Breaking the Speed-Accuracy Tradeoff in Real-Time Quantum Error Correction},
  author        = {Toshio, Riki and Kishi, Kaito and Fujisaki, Jun and Oshima, Hirotaka and Sato, Shintaro and Fujii, Keisuke},
  year          = {2025},
  eprint        = {2510.25222},
  archivePrefix = {arXiv},
  primaryClass  = {quant-ph}
}

@article{skoric2023parallel,
  title         = {Parallel window decoding enables scalable fault tolerant quantum computation},
  author        = {Skoric, Luka and Browne, Dan E. and Barnes, Kenton M. and Gillespie, Neil I. and Campbell, Earl T.},
  journal       = {Nature Communications},
  volume        = {14},
  number        = {1},
  pages         = {7040},
  year          = {2023},
  doi           = {10.1038/s41467-023-42482-1}
}

@misc{delfosse2023choose,
  title         = {How to choose a decoder for a fault-tolerant quantum computer? {The} speed vs accuracy trade-off},
  author        = {Delfosse, Nicolas and Paz, Andres and Vaschillo, Alexander and Svore, Krysta M.},
  year          = {2023},
  eprint        = {2310.15313},
  archivePrefix = {arXiv},
  primaryClass  = {quant-ph}
}

@article{wu2025micro,
  title         = {{Micro Blossom}: Accelerated Minimum-Weight Perfect Matching Decoding for Quantum Error Correction},
  author        = {Wu, Yue and Liyanage, Namitha and Zhong, Lin},
  journal       = {Proc. 30th {ACM} International Conference on Architectural Support for Programming Languages and Operating Systems, Volume 2 ({ASPLOS} '25)},
  publisher     = {ACM},
  pages         = {639--654},
  year          = {2025},
  doi           = {10.1145/3676641.3716005}
}

@article{venere2024fpga,
  title         = {Towards the Acceleration of the {Sparse Blossom} Algorithm for Quantum Error Correction},
  author        = {Venere, Marco and Guerrini, Valentino and Branchini, Beatrice and Conficconi, Davide and Sciuto, Donatella and Santambrogio, Marco D.},
  journal       = {Proc. 2024 {IEEE} International Parallel and Distributed Processing Symposium Workshops ({IPDPSW})},
  publisher     = {IEEE},
  pages         = {106--110},
  year          = {2024},
  doi           = {10.1109/IPDPSW63119.2024.00033}
}

@article{rockafellar1991scenarios,
  title         = {Scenarios and Policy Aggregation in Optimization Under Uncertainty},
  author        = {Rockafellar, R. T. and Wets, Roger J.-B.},
  journal       = {Mathematics of Operations Research},
  volume        = {16},
  number        = {1},
  pages         = {119--147},
  year          = {1991},
  doi           = {10.1287/moor.16.1.119}
}

@article{watson2011progressive,
  title         = {Progressive hedging innovations for a class of stochastic mixed-integer resource allocation problems},
  author        = {Watson, Jean-Paul and Woodruff, David L.},
  journal       = {Computational Management Science},
  volume        = {8},
  number        = {4},
  pages         = {355--370},
  year          = {2011},
  doi           = {10.1007/s10287-010-0125-4}
}

@article{komodakis2011mrf,
  title         = {{MRF} Energy Minimization and Beyond via Dual Decomposition},
  author        = {Komodakis, N. and Paragios, N. and Tziritas, G.},
  journal       = {IEEE Transactions on Pattern Analysis and Machine Intelligence},
  volume        = {33},
  number        = {3},
  pages         = {531--552},
  year          = {2011},
  doi           = {10.1109/TPAMI.2010.108}
}

@incollection{sontag2011introduction,
  title         = {Introduction to Dual Decomposition for Inference},
  author        = {Sontag, David and Globerson, Amir and Jaakkola, Tommi},
  booktitle     = {Optimization for Machine Learning},
  editor        = {Sra, Suvrit and Nowozin, Sebastian and Wright, Stephen J.},
  publisher     = {MIT Press},
  address       = {Cambridge, MA},
  pages         = {219--254},
  year          = {2011},
  doi           = {10.7551/mitpress/8996.003.0010}
}

@article{fisher1981lagrangian,
  title         = {The {Lagrangian} Relaxation Method for Solving Integer Programming Problems},
  author        = {Fisher, Marshall L.},
  journal       = {Management Science},
  volume        = {27},
  number        = {1},
  pages         = {1--18},
  year          = {1981},
  doi           = {10.1287/mnsc.27.1.1}
}

@article{boyd2011distributed,
  title         = {Distributed Optimization and Statistical Learning via the Alternating Direction Method of Multipliers},
  author        = {Boyd, Stephen and Parikh, Neal and Chu, Eric and Peleato, Borja and Eckstein, Jonathan},
  journal       = {Foundations and Trends in Machine Learning},
  volume        = {3},
  number        = {1},
  pages         = {1--122},
  year          = {2011},
  doi           = {10.1561/2200000016}
}

@article{feldman2005using,
  title         = {Using Linear Programming to Decode Binary Linear Codes},
  author        = {Feldman, J. and Wainwright, M. J. and Karger, D. R.},
  journal       = {IEEE Transactions on Information Theory},
  volume        = {51},
  number        = {3},
  pages         = {954--972},
  year          = {2005},
  doi           = {10.1109/TIT.2004.842696}
}

@article{barman2013decomposition,
  title         = {Decomposition Methods for Large Scale {LP} Decoding},
  author        = {Barman, Siddharth and Liu, Xishuo and Draper, Stark C. and Recht, Benjamin},
  journal       = {IEEE Transactions on Information Theory},
  volume        = {59},
  number        = {12},
  pages         = {7870--7886},
  year          = {2013},
  doi           = {10.1109/TIT.2013.2281372}
}

@article{gravel2008divide,
  title         = {Divide and concur: A general approach to constraint satisfaction},
  author        = {Gravel, Simon and Elser, Veit},
  journal       = {Physical Review E},
  volume        = {78},
  number        = {3},
  pages         = {036706},
  year          = {2008},
  doi           = {10.1103/PhysRevE.78.036706}
}

@article{yedidia2011divide,
  title         = {Divide and concur and difference-map {BP} decoders for {LDPC} codes},
  author        = {Yedidia, Jonathan S. and Wang, Yige and Draper, Stark C.},
  journal       = {IEEE Transactions on Information Theory},
  volume        = {57},
  number        = {2},
  pages         = {786--802},
  year          = {2011},
  doi           = {10.1109/TIT.2010.2094815}
}

@article{huangfu2018parallelizing,
  title         = {Parallelizing the dual revised simplex method},
  author        = {Huangfu, Q. and Hall, J. A. J.},
  journal       = {Mathematical Programming Computation},
  volume        = {10},
  number        = {1},
  pages         = {119--142},
  year          = {2018},
  doi           = {10.1007/s12532-017-0130-5}
}

@article{brent1980improved,
  title         = {An improved {Monte Carlo} factorization algorithm},
  author        = {Brent, Richard P.},
  journal       = {BIT Numerical Mathematics},
  volume        = {20},
  number        = {2},
  pages         = {176--184},
  year          = {1980},
  doi           = {10.1007/BF01933190}
}

@misc{lee2026consensusmatching,
  title        = {consensus-matching},
  author       = {Lee, Seok-Hyung},
  year         = {2026},
  howpublished = {\url{https://github.com/seokhyung-lee/consensus-matching}}
}

\end{document}

\title{Supplementary Information for ``Consensus matching decoder for quantum low-density parity-check codes under circuit-level noise''}

\author{Seok-Hyung Lee}
\email[Corresponding author: ]{seokhyunglee@skku.edu}
\affiliation{Department of Quantum Information Engineering \& Department of Quantum Engineering, Sungkyunkwan University, Suwon 16419, Republic of Korea}
\author{Jonghyun Lee}
\email{Jonghyun74.lee@lge.com}
\affiliation{Next-Generation Computing Research Lab., LG Electronics, Gangseo-gu, Seoul, Republic of Korea}
\author{Jinyoung Ha}
\email{jinyoung.ha@lge.com}
\affiliation{Next-Generation Computing Research Lab., LG Electronics, Gangseo-gu, Seoul, Republic of Korea}
\author{Byungkyu Ahn}
\email{Byungkyu.ahn@lge.com}
\affiliation{Next-Generation Computing Research Lab., LG Electronics, Gangseo-gu, Seoul, Republic of Korea}

\maketitle

%% ==================================================================
\section*{Supplementary Note 1: Matching and Relay-BP on the rotated surface code}

The Introduction of the main text starts from the observation that, on a graphlike model, MWPM is much faster than BP-based decoders.
Here we quantify this difference by running both kinds of decoders on the same circuits under the same timing conditions.

We generate Z-basis memory circuits of the rotated surface code with distances $d=5$, 9 and 13 and $d$ syndrome rounds using Stim~\cite{gidney2021stim}, under SD6 noise~\cite{gidney2021fault} at $p=10^{-3}$, $2\times10^{-3}$ and $3\times10^{-3}$.
We keep only the detectors of the Z checks in the DEM and decode it with PyMatching~\cite{higgott2022pymatching,higgott2025sparse} in its default configuration and with Relay-BP~\cite{muller2025relay}.
For Relay-BP we take the setting of the gross-code benchmark of the Relay-BP paper (Relay-BP-1), that is, $\gamma_0=0.125$, 80 initial iterations, 60 iterations per leg, memory strengths drawn uniformly from $[-0.24,0.66]$, $R=301$ and $S=1$, and we do not retune it for the surface code.
Both the logical error rates and the times are obtained with PyMatching 2.3.1 and the public release 0.2.2 of Relay-BP.

For the logical error rates, we collect shots for each setting until 100 logical errors are observed or 30,000,000 shots are reached, with at least 100,400 shots.
The logical error rate per round, $\epsL=1-\qty(1-\PL)^{1/d}$, and its Wilson 95\% interval are computed in the same way as for BB144 and HGP225 in the main text.

The times are measured separately from these runs, in the same way as the decoding times of the main text: on a single thread of an Apple M4 processor, for 100,000 shots, excluding compilation and warm-up.
For each setting, the two decoders decode in turn one newly sampled set of detection events.
For each decoder, after compilation and 100 warm-up shots, we time only the call that decodes one shot, for each of the 100,000 shots, and exclude the sampling, the comparison with the true observables and the storage of the results.

\begin{figure}[t]
  \centering
  \includegraphics[width=\textwidth]{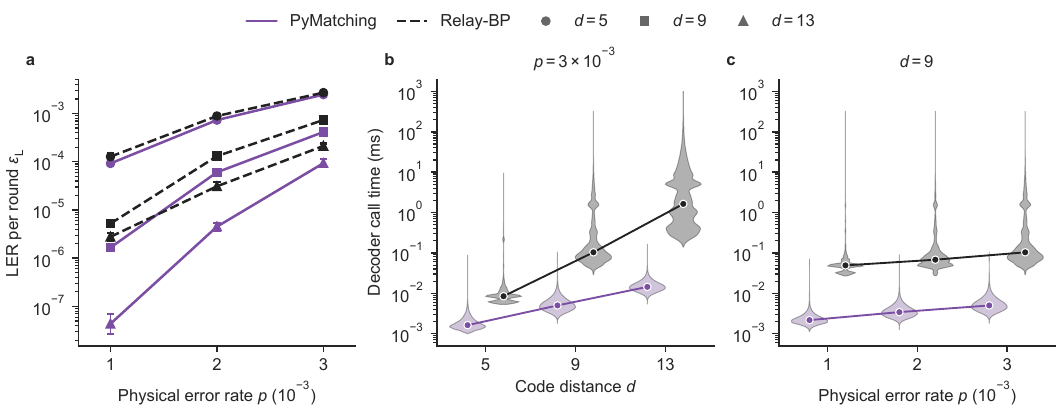}
  \caption{\textbf{PyMatching and Relay-BP on the rotated surface code.}
  \textbf{a}~Logical error rate per round $\epsL$ as a function of the physical error rate $p$.
  Solid lines are PyMatching and dashed lines are Relay-BP, the marker shape indicates the distance $d$, and the error bars are Wilson 95\% intervals.
  \textbf{b}~Decoder call time as a function of the distance at $p=3\times10^{-3}$.
  \textbf{c}~Decoder call time as a function of $p$ at $d=9$.
  In \textbf{b} and \textbf{c}, each violin shows all 100,000 calls of one decoder in one setting on a logarithmic scale, and the markers and lines indicate the medians.}
  \label{fig:surface}
\end{figure}

Across the nine settings, the call time of PyMatching is shorter than that of Relay-BP by a factor of 5.8--590 in the mean, 4.8--110 in the median and 21--12,000 in the p99.9 (Supplementary Table~\ref{tab:surface} and Supplementary Fig.~\ref{fig:surface}b,c).
The ratios of the means and of the p99.9 values grow with both $d$ and $p$, and the ratio of the medians grows with $d$.
The point estimate of the logical error rate per round is lower for PyMatching in all nine settings, and the Wilson 95\% intervals of the two decoders overlap only at $d=5$ and $p=3\times10^{-3}$ (Supplementary Fig.~\ref{fig:surface}a).

The difference in speed follows from how the two algorithms use the syndrome.
Sparse blossom grows a region around each detection event and matches the regions that collide, so for a syndrome in which the errors are sparse it examines only a small part of the detector graph and in effect solves well-separated error clusters independently~\cite{higgott2025sparse}.
Under the assumption that the distribution of cluster sizes decays exponentially, its expected running time is linear in the number of detectors; for the surface code, a nearly linear scaling was observed below the threshold, and $O(M^{1.32})$ even above it, where $M$ is the number of detectors~\cite{higgott2025sparse}.
BP, in contrast, recomputes in every iteration the messages between all checks and errors and the marginals of all errors, so the cost of one iteration is proportional to the size of the whole DEM regardless of the weight of the syndrome, and the iterations are repeated until convergence~\cite{muller2025relay}.
With the setting used here, Relay-BP stops as soon as it finds one converged solution, but if it does not converge within the first 80 iterations, it runs up to 301 further legs of 60 iterations each.

\begin{table}[t]
  \caption{\textbf{PyMatching and Relay-BP on the rotated surface code.}
  Logical error rate per round $\epsL$ and the median and mean of the decoder call time for SD6 Z-basis memories with $d$ rounds, with only the detectors of the Z checks.
  The times come from a single-thread measurement on an Apple M4 processor, separate from the runs for the logical error rates.
  The logical error rate of PyMatching at $d=13$ and $p=10^{-3}$ is based on 17 errors observed in 30,000,000 shots.}
  \label{tab:surface}
  \centering
  \begin{tabular}{@{}rrrrrrrr@{}}
    \toprule
    & & \multicolumn{2}{c}{$\epsL$} & \multicolumn{2}{c}{Median ($\mu$s)} & \multicolumn{2}{c}{Mean ($\mu$s)} \\
    \cmidrule(lr){3-4}\cmidrule(lr){5-6}\cmidrule(l){7-8}
    $d$ & $p$ & PyMatching & Relay-BP & PyMatching & Relay-BP & PyMatching & Relay-BP \\
    \midrule
    5 & 0.001 & $9.2\times10^{-5}$ & $1.3\times10^{-4}$ & 1.25 & 6.00 & 1.39 & 8.09 \\
    5 & 0.002 & $7.3\times10^{-4}$ & $8.9\times10^{-4}$ & 1.42 & 7.75 & 1.65 & 13.0 \\
    5 & 0.003 & $2.5\times10^{-3}$ & $2.7\times10^{-3}$ & 1.62 & 8.46 & 1.94 & 19.4 \\
    9 & 0.001 & $1.7\times10^{-6}$ & $5.2\times10^{-6}$ & 2.17 & 49.2 & 2.40 & 127 \\
    9 & 0.002 & $6.0\times10^{-5}$ & $1.3\times10^{-4}$ & 3.42 & 67.9 & 3.88 & 413 \\
    9 & 0.003 & $4.1\times10^{-4}$ & $7.3\times10^{-4}$ & 5.00 & 104 & 5.72 & 884 \\
    13 & 0.001 & $4.4\times10^{-8}$ & $2.8\times10^{-6}$ & 4.38 & 202 & 4.70 & 771 \\
    13 & 0.002 & $4.5\times10^{-6}$ & $3.1\times10^{-5}$ & 8.38 & 426 & 9.02 & 3,220 \\
    13 & 0.003 & $9.4\times10^{-5}$ & $2.1\times10^{-4}$ & 14.4 & 1,640 & 15.6 & 9,190 \\
    \bottomrule
  \end{tabular}
\end{table}

%% ==================================================================
\section*{Supplementary Note 2: Decoding the full XYZ model}

The main text uses XZ-decoding, which decodes the X-type and Z-type detectors separately, and takes the correlations between the X and Z components of Y faults into account only through the XYZ-BP posterior weights.
Here we examine XYZ-decoding, in which consensus matching decodes the joint XYZ model that contains both types of detectors in a single DEM, and how it changes the logical error rate and the decoding time for the same BB144 circuit.

The joint XYZ DEM of the BB144 Z-basis memory (12 rounds, SD6 noise, $p=0.003$), in which no fault is decomposed, has 1,872 detectors and 69,840 faults, about eight times the 8,784 faults of the Z model of the main text.
We generate its region family with the same descending-$Q$ search as for HGP225 in the main text, using the orbits of time period $\tau=1$ and four seeds.
The selected family, that of seed 0, has $Q=6$ regions of 360, 360, 360, 384, 384 and 384 detectors; the search did not reach the lower bound of 5, so the minimality of $Q$ is not certified.
We choose $\qty(\eta,\beta)=\qty(2,4)$ by comparing 20 grid points on the same 25,000 shots at $B=2048$.

We combine two options for the stage in front of consensus matching (none, or XYZ-BP with at most 40 iterations and $\gamma_0=0.125$), 14 sweep budgets ($B=0$ and $B=2^0,\dots,2^{12}$) and the Relay-BP settings $R\in\qty{64,128,301,601}$ and $S\in\qty{1,2,3,5}$, which gives 448 configurations.
As in the main text, XYZ-BP runs BP on the joint XYZ model, returns its result if it converges and otherwise passes its posterior probabilities to consensus matching as weights.
In the XZ-decoding of the main text, XYZ-BP runs on the joint XYZ model while consensus matching decodes the Z model; here, in contrast, the posterior and consensus matching both use the same joint XYZ model, so XYZ-BP also takes the role of the BP gate and no separate gate is used.
The logical error rates are evaluated on the first common prefix of 215,351 shots, the shortest prefix on which all 448 configurations reach 100 errors, and the runtimes on the first 100,000 shots of the same sequence, on a single thread of an Apple M4 processor.
As in Fig.~3 of the main text, we group the configurations into three families: Relay-BP alone (16 configurations), + Consensus (208) and + XYZ-BP posterior + Consensus (208).

\begin{figure}[t]
  \centering
  \includegraphics[width=\textwidth]{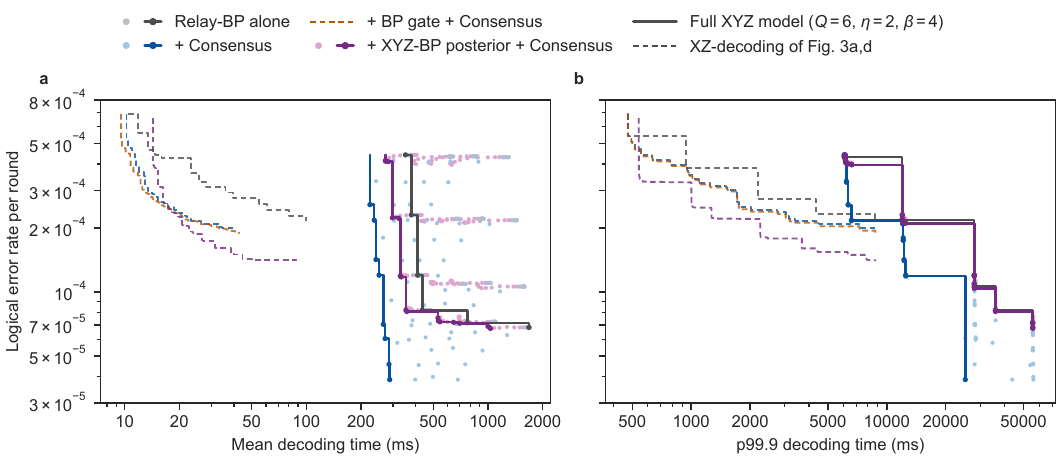}
  \caption{\textbf{Decoding the full XYZ model.}
  Joint XYZ DEM of BB144 at $p=0.003$, decoded with the $Q=6$ family of the descending-$Q$ search and $\qty(\eta,\beta)=\qty(2,4)$ in 448 configurations.
  Logical error rate per round against \textbf{a}~the mean and \textbf{b}~the p99.9 decoding time.
  Faint points are the individual configurations, and solid step lines are the frontiers of the families (Relay-BP alone, 16 configurations; + Consensus, 208; + XYZ-BP posterior + Consensus, 208).
  Dashed lines are the frontiers of the four XZ-decoding families of Fig.~3a,d of the main text in the same colors, where purple is the + BP gate + XYZ-BP posterior + Consensus family and orange is the + BP gate + Consensus family, which has no counterpart on the joint model.
  The logical error rates use the first common 215,351 shots, and the runtimes the first 100,000 shots of the same sequence.}
  \label{fig:fullxyz}
\end{figure}

Relay-BP alone on the joint XYZ model reaches a lowest logical error rate per round of $6.8\times10^{-5}$ at $\qty(R,S)=\qty(601,5)$ with 176 errors, which is already below the lowest value of the four XZ-decoding families, $1.4\times10^{-4}$ for the XYZ-BP posterior family (Supplementary Table~\ref{tab:fullxyz}).
Adding consensus matching with $B=4096$ to the same Relay-BP setting reduces the number of errors from 176 to 100, that is, by 43\%, with an agreement rate of 84.3\%, and shortens the mean decoding time from 1,678\,ms to 682\,ms.
The lowest logical error rate of the + Consensus family, $3.9\times10^{-5}$, is 0.28 times the lowest value of XZ-decoding.
Relative to the frontier of Relay-BP alone on the joint model, the largest reduction factors of the + Consensus family are 6.3 for the mean and 4.2 for the p99.9 decoding time at equal logical error rate, and 11.4 for the logical error rate at equal mean decoding time (Supplementary Fig.~\ref{fig:fullxyz}).
For the + XYZ-BP posterior + Consensus family, at equal logical error rate the mean decoding time is 1.2--3.8 times and the p99.9 is 0.99--2.3 times that of the + Consensus family.
At the same $\qty(601,5)$ and $B=4096$, its number of errors increases to 186, and its lowest logical error rate is only $6.7\times10^{-5}$.

The cost of XYZ-decoding is its decoding time.
The mean decoding times of all configurations on the joint XYZ model lie between 224 and 1,701\,ms, above the largest mean of the XZ-decoding configurations, 137\,ms.
Their p99.9 values lie between 6.1 and 56\,s, so only the lower end of this range overlaps with the largest p99.9 of XZ-decoding, 9.0\,s.

XYZ-decoding uses the correlations of Y faults directly within the DEM, so Relay-BP alone already reaches a lower logical error rate than every XZ-decoding family, and consensus matching reduces both the errors and the mean decoding time of the same Relay-BP setting on this model as well.
However, every configuration has a longer mean decoding time than any XZ-decoding configuration, so the frontier comparison of the main text is made with XZ-decoding, and we present the results of this note as evidence that consensus matching also works for XYZ-decoding.
The family, $Q$, $\qty(\eta,\beta)$ and the shots used for the logical error rates all differ from those of XZ-decoding, so the difference between the two approaches cannot be attributed to a single factor.

\begin{table}[t]
  \caption{\textbf{Full XYZ decoding of BB144 at $p=0.003$.}
  Number of errors in 215,351 shots, logical error rate per round $\epsL$ and decoding times of the configuration with the lowest logical error rate in each family, and of the Relay-BP-alone configuration with the lowest logical error rate, $\qty(R,S)=\qty(601,5)$, combined with $B=4096$.
  The last row is the configuration with the lowest logical error rate of XZ-decoding in the main text (245,500 shots).}
  \label{tab:fullxyz}
  \centering
  \begin{tabular}{@{}llrrrr@{}}
    \toprule
    Family & Configuration & Errors & $\epsL$ & Mean (ms) & p99.9 (ms) \\
    \midrule
    Relay-BP alone & $(601,5)$ & 176 & $6.8\times10^{-5}$ & 1,678 & 55,636 \\
    + Consensus & $(601,1)$, $B=4096$ & 100 & $3.9\times10^{-5}$ & 288 & 25,180 \\
    + Consensus & $(601,5)$, $B=4096$ & 100 & $3.9\times10^{-5}$ & 682 & 56,122 \\
    + XYZ-BP posterior + Consensus & $(601,5)$, $B=256$ & 174 & $6.7\times10^{-5}$ & 1,031 & 55,734 \\
    + XYZ-BP posterior + Consensus & $(601,5)$, $B=4096$ & 186 & $7.2\times10^{-5}$ & 985 & 56,146 \\
    \midrule
    XZ-decoding, XYZ-BP posterior & Fig.~3a of the main text & 413 & $1.4\times10^{-4}$ & 88 & 8,753 \\
    \bottomrule
  \end{tabular}
\end{table}

%% Start on a new page so that Supplementary Fig. 2 (a float) is placed before this note.
\newpage
%% ==================================================================
\section*{Supplementary Note 3: Representative configurations and the fixed-fallback analysis}

The frontiers in Fig.~3 of the main text are held by different configurations at different logical error rates, and the frontier of the mean decoding time and that of the p99.9 are in general held by different configurations.
A decoder in use, however, runs with one configuration.
In this note we therefore select, for each code, six representative configurations that lie close to the frontiers of both the mean and the p99.9 decoding time at once, and we list their settings and numerical results.

Among all configurations of the four families, we consider those whose mean and p99.9 decoding times are both within 120\% of the combined frontier of the four families at the same logical error rate, and we select six of them that are spread over the logical error rates.
For BB144, we select configurations that satisfy this condition at both $p=0.003$ and $p=0.001$ and whose logical error rate per round at $p=0.003$ is below $5\times10^{-4}$.

\begin{figure}[H]
  \centering
  \includegraphics[width=\textwidth]{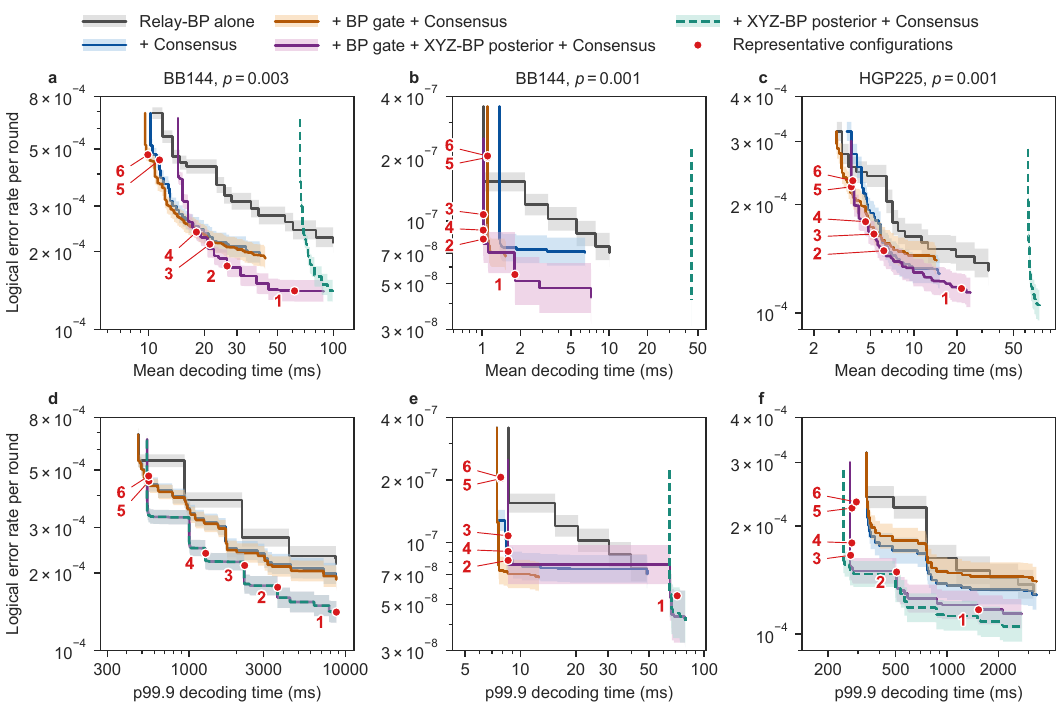}
  \caption{\textbf{Representative configurations on the frontiers.}
  Frontiers of the four families as in Fig.~3 of the main text, without the external baselines; the bands follow the Wilson 95\% intervals of the configurations on the frontiers.
  Logical error rate per round against the mean (\textbf{a}--\textbf{c}) and the p99.9 (\textbf{d}--\textbf{f}) decoding time for BB144 at $p=0.003$ (\textbf{a},~\textbf{d}), BB144 at $p=0.001$ (\textbf{b},~\textbf{e}) and HGP225 at $p=0.001$ (\textbf{c},~\textbf{f}).
  The dashed line is the frontier of the + XYZ-BP posterior + Consensus family, which has no BP gate and runs XYZ-BP on every shot.
  Red markers are the six representative configurations of each code, numbered as in Supplementary Table~\ref{tab:repbb} for BB144, where the same six configurations appear at both physical error rates, and as in Supplementary Table~\ref{tab:rephgp} for HGP225.}
  \label{fig:representatives}
\end{figure}

Supplementary Fig.~\ref{fig:representatives} marks the selected configurations on the frontiers of Fig.~3 of the main text.
Supplementary Tables~\ref{tab:repbb} and~\ref{tab:rephgp} list, for BB144 and HGP225, the setting of each stage of these configurations and their logical error rates and decoding times.

Supplementary Fig.~\ref{fig:representatives} also shows the frontier of the XYZ-BP posterior family without a BP gate (+ XYZ-BP posterior + Consensus, 450 configurations), in which XYZ-BP runs on every shot; this family is not part of the selection above.
Compared with the family with a BP gate, it reaches nearly the same lowest logical error rates with a much longer mean decoding time and no consistent advantage in the p99.9, so we do not consider it further in the main text.

The two pipelines with a BP gate can also run without consensus matching ($B=0$), so that the shots not finished by the BP stages go directly to Relay-BP; these configurations are not part of the families of Fig.~3 of the main text.
They account for a small part of the reductions over Relay-BP alone for BB144 at $p=0.003$ and for HGP225, and for most of the reduction of the mean decoding time for BB144 at $p=0.001$, where a BP gate of at most 80 iterations finishes 99.9\% of the shots.
Relative to the combined frontier of Relay-BP alone and these two pipelines, the largest reductions by the consensus families are 4.0--5.0 times for the mean decoding time, 6.4--7.5 times for the p99.9 and 1.3--2.0 times for the logical error rate.

% Supplementary Table 3 does not fit below the figure; break the page here so that the page is not stretched.
\newpage

\begin{table}[H]
  \caption{\textbf{Representative configurations for BB144.}
  Each configuration is evaluated at $p=0.003$ and at $p=0.001$.
  The settings are grouped by stage.
  The BP gate runs at most $n_{\mathrm{gate}}$ iterations with memory strength $\gamma_{\mathrm{gate}}$, where $\gamma_{\mathrm{gate}}=0$ means no memory.
  XYZ-BP runs at most $n_{\mathrm{XYZ}}$ iterations with memory strength $\gamma_0$ and passes its posterior probabilities to consensus matching as weights; a dash means that this stage is omitted and consensus matching uses physical weights.
  Consensus matching runs with the sweep budget $B$, and the Relay-BP fallback uses the setting $\qty(R,S)$.
  All configurations use the $Q=3$ family and $\qty(\eta,\beta)=\qty(2,2.83)$, and Relay-BP uses the memory strength 0.125 in its initial iterations and the interval $[-0.24,0.66]$ for its later legs.
  The remaining columns give the number of logical errors, the logical error rate per round $\epsL$, and the mean and p99.9 decoding times, each with its ratio to the combined frontier at the same $\epsL$.}
  \label{tab:repbb}
  \centering
  \small
  \setlength{\tabcolsep}{4.5pt}
  \begin{tabular}{@{}rrrrrrrrrrrrrrr@{}}
    \toprule
    & \multicolumn{2}{c}{BP gate} & \multicolumn{2}{c}{XYZ-BP} & \multicolumn{1}{c}{Consensus} & \multicolumn{2}{c}{Relay-BP} & & & & \multicolumn{2}{c}{Mean} & \multicolumn{2}{c}{p99.9} \\
    \cmidrule(lr){2-3}\cmidrule(lr){4-5}\cmidrule(lr){6-6}\cmidrule(lr){7-8}\cmidrule(lr){12-13}\cmidrule(l){14-15}
    No. & $n_{\mathrm{gate}}$ & $\gamma_{\mathrm{gate}}$ & $n_{\mathrm{XYZ}}$ & $\gamma_0$ & $B$ & $R$ & $S$ & $p$ & Errors & $\epsL$ & ms & Ratio & ms & Ratio \\
    \midrule
    1 & 80 & 0 & 40 & 0.125 & 256 & 1201 & 9 & 0.003 & 415 & $1.41\times10^{-4}$ & 61.7 & 1.00 & 8,760 & 1.00 \\
     &  &  &  &  &  &  &  & 0.001 & 58 & $5.52\times10^{-8}$ & 1.82 & 1.00 & 71.3 & 1.10 \\
    2 & 80 & 0.125 & 40 & 0.125 & 256 & 1201 & 3 & 0.003 & 518 & $1.76\times10^{-4}$ & 26.6 & 1.00 & 3,690 & 1.00 \\
     &  &  &  &  &  &  &  & 0.001 & 86 & $8.18\times10^{-8}$ & 1.02 & 1.00 & 8.57 & 1.13 \\
    3 & 80 & 0.125 & 40 & 0.125 & 256 & 301 & 3 & 0.003 & 629 & $2.14\times10^{-4}$ & 21.4 & 1.03 & 2,270 & 1.01 \\
     &  &  &  &  &  &  &  & 0.001 & 113 & $1.07\times10^{-7}$ & 1.02 & 1.00 & 8.57 & 1.13 \\
    4 & 80 & 0.125 & 40 & 0.125 & 256 & 1201 & 1 & 0.003 & 701 & $2.38\times10^{-4}$ & 18.1 & 1.00 & 1,280 & 1.01 \\
     &  &  &  &  &  &  &  & 0.001 & 95 & $9.04\times10^{-8}$ & 1.02 & 1.00 & 8.57 & 1.13 \\
    5 & 40 & 0.125 & -- & -- & 1024 & 64 & 2 & 0.003 & 990 & $4.53\times10^{-4}$ & 11.4 & 1.13 & 553 & 1.03 \\
     &  &  &  &  &  &  &  & 0.001 & 450 & $2.03\times10^{-7}$ & 1.11 & 1.09 & 7.81 & 1.05 \\
    6 & 40 & 0.125 & -- & -- & 1024 & 64 & 1 & 0.003 & 1,037 & $4.75\times10^{-4}$ & 9.88 & 1.00 & 552 & 1.07 \\
     &  &  &  &  &  &  &  & 0.001 & 457 & $2.06\times10^{-7}$ & 1.11 & 1.08 & 7.81 & 1.05 \\
    \bottomrule
  \end{tabular}
\end{table}

\begin{table}[H]
  \caption{\textbf{Representative configurations for HGP225 at $p=0.001$.}
  Same columns as in Supplementary Table~\ref{tab:repbb}.
  All configurations use the $Q=6$ family and $\qty(\eta,\beta)=\qty(2,2)$, and Relay-BP uses the memory strength 0.05 in its initial iterations and the interval $[-0.287,0.627]$ for its later legs.}
  \label{tab:rephgp}
  \centering
  \small
  \setlength{\tabcolsep}{4.5pt}
  \begin{tabular}{@{}rrrrrrrrrrrrrr@{}}
    \toprule
    & \multicolumn{2}{c}{BP gate} & \multicolumn{2}{c}{XYZ-BP} & \multicolumn{1}{c}{Consensus} & \multicolumn{2}{c}{Relay-BP} & & & \multicolumn{2}{c}{Mean} & \multicolumn{2}{c}{p99.9} \\
    \cmidrule(lr){2-3}\cmidrule(lr){4-5}\cmidrule(lr){6-6}\cmidrule(lr){7-8}\cmidrule(lr){11-12}\cmidrule(l){13-14}
    No. & $n_{\mathrm{gate}}$ & $\gamma_{\mathrm{gate}}$ & $n_{\mathrm{XYZ}}$ & $\gamma_0$ & $B$ & $R$ & $S$ & Errors & $\epsL$ & ms & Ratio & ms & Ratio \\
    \midrule
    1 & 20 & 0 & 40 & 0.05 & 8 & 1201 & 5 & 446 & $1.17\times10^{-4}$ & 21.6 & 1.00 & 1,530 & 1.00 \\
    2 & 40 & 0.05 & 40 & 0.05 & 512 & 601 & 2 & 568 & $1.49\times10^{-4}$ & 6.17 & 1.00 & 506 & 1.00 \\
    3 & 40 & 0.05 & 40 & 0.05 & 128 & 601 & 1 & 632 & $1.66\times10^{-4}$ & 5.27 & 1.00 & 272 & 1.01 \\
    4 & 80 & 0 & 40 & 0.05 & 128 & 301 & 1 & 684 & $1.79\times10^{-4}$ & 4.60 & 1.02 & 276 & 1.03 \\
    5 & 80 & 0.05 & 40 & 0.05 & 128 & 64 & 1 & 855 & $2.24\times10^{-4}$ & 3.65 & 1.04 & 277 & 1.03 \\
    6 & 80 & 0.05 & 40 & 0.05 & 8 & 64 & 1 & 889 & $2.33\times10^{-4}$ & 3.75 & 1.09 & 294 & 1.09 \\
    \bottomrule
  \end{tabular}
\end{table}

Figures~5 and~6 of the main text add stages in front of two fixed Relay-BP settings, and Supplementary Table~\ref{tab:fixedsettings} lists the setting of each stage.
The strong fallback $\qty(R,S)=\qty(1201,7)$ is one of the two settings that lie on all four Relay-BP-alone frontiers of BB144, for the mean and p99.9 decoding times at both values of $p$, and the weak fallback $\qty(R,S)=\qty(301,1)$ is also the fallback of Figs.~7 and~8 of the main text and of the search for $\qty(\eta,\beta)$.
Each gated family uses one of the six gate settings with both fallbacks: the one whose points in Fig.~5 of the main text, for both fallbacks, the seven budgets and both runtime metrics, lie closest on average to the frontier of the same family in Fig.~3 of the main text, measured by the Euclidean distance in the log-log plane.

\begin{figure}[H]
  \centering
  \includegraphics[width=0.55\textwidth]{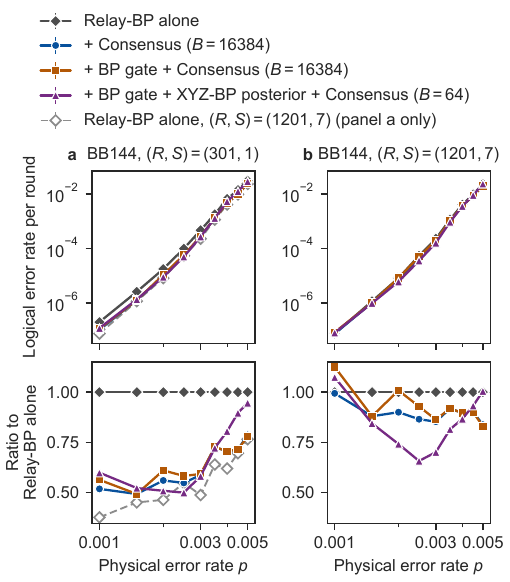}
  \caption{\textbf{Logical error rate versus physical error rate.}
  \textbf{a},~\textbf{b}~BB144 with the weak fallback $\qty(R,S)=\qty(301,1)$ and the strong fallback $\qty(R,S)=\qty(1201,7)$, respectively.
  The upper panels show the logical error rate per round (Wilson 95\% intervals), and the lower panels its ratio to Relay-BP alone in the same column.
  The dashed gray line in \textbf{a} is Relay-BP with $\qty(R,S)=\qty(1201,7)$, and its ratio is also taken relative to Relay-BP with $\qty(R,S)=\qty(301,1)$.
  The settings of each stage are listed in Supplementary Table~\ref{tab:fixedsettings}.}
  \label{fig:psweep}
\end{figure}

Supplementary Fig.~\ref{fig:psweep} shows the logical error rate of BB144 at $p=0.001,\dots,0.005$ with the same settings, at the largest budget measured for each path.
The contrast between the two fallbacks holds at every $p$: adding consensus matching to the weak fallback lowers the logical error rate by 21--51\%, with the larger gains at $p\le0.003$, whereas the gain for the strong fallback is small.
Compared in the logical error rate alone, without regard to the decoding time, the three decoders differ little from one another.
A larger budget does not always give a lower error rate; for example, at $p=0.001$ and $\qty(R,S)=\qty(1201,7)$, the XYZ-BP posterior path gives 82 logical errors with $B=16$ and 85 with $B=64$.

\begin{table}[H]
  \caption{\textbf{Settings of the fixed-fallback analysis.}
  Settings of Figs.~5 and~6 of the main text and of Supplementary Fig.~\ref{fig:psweep}.
  The BP gate runs at most $n_{\mathrm{gate}}$ iterations with memory strength $\gamma_{\mathrm{gate}}$, where $\gamma_{\mathrm{gate}}=0$ means no memory, and XYZ-BP runs at most $n_{\mathrm{XYZ}}$ iterations with memory strength $\gamma_0$.
  The BB144 column applies to every $p$, and Supplementary Fig.~\ref{fig:psweep} contains BB144 only.}
  \label{tab:fixedsettings}
  \centering
  \small
  \begin{tabular}{@{}lcc@{}}
    \toprule
    & BB144 & HGP225 \\
    \midrule
    Weak fallback $\qty(R,S)$ & \multicolumn{2}{c}{$\qty(301,1)$} \\
    Strong fallback $\qty(R,S)$ & \multicolumn{2}{c}{$\qty(1201,7)$} \\
    BP gate $\qty(n_{\mathrm{gate}},\gamma_{\mathrm{gate}})$ & & \\
    \quad physical weights & $\qty(80,0.125)$ & $\qty(20,0)$ \\
    \quad XYZ-BP posterior weights & $\qty(80,0.125)$ & $\qty(40,0.05)$ \\
    XYZ-BP $\qty(n_{\mathrm{XYZ}},\gamma_0)$ & $\qty(40,0.125)$ & $\qty(40,0.05)$ \\
    Step sizes $\qty(\eta,\beta)$ & $\qty(2,2.83)$ & $\qty(2,2)$ \\
    Budget $B$ & & \\
    \quad Fig.~5 of the main text & \multicolumn{2}{c}{$4,16,\dots,16384$} \\
    \quad Fig.~6 of the main text & \multicolumn{2}{c}{16384} \\
    \quad Supplementary Fig.~\ref{fig:psweep}, physical weights & 16384 & -- \\
    \quad Supplementary Fig.~\ref{fig:psweep}, XYZ-BP posterior weights & 64 & -- \\
    \bottomrule
  \end{tabular}
\end{table}

%% Each of Notes 4-6 and 8 starts on a new page so that its [H] figure stays with its text.
\newpage
%% ==================================================================
\section*{Supplementary Note 4: Consensus matching as a post-selection strategy}

In this note we run consensus matching without a fallback and accept only the shots that are finished by the stages in front of the fallback.
That is, we accept the shots on which the BP gate or XYZ-BP converges and the shots that reach agreement within $B$ sweeps, and we reject the remaining shots, which would have been passed to the fallback.
The rejection rate is the fraction of all shots that are rejected, and the logical error rate is counted on the accepted shots only.
We consider four paths: Consensus and BP gate + Consensus, both with physical weights; BP gate + XYZ-BP posterior + Consensus; and XYZ-BP posterior + Consensus, which runs XYZ-BP on every shot without a BP gate.
The families, the step sizes and the BP gate settings are those of Fig.~5 of the main text.

\begin{figure}[H]
  \centering
  \includegraphics[width=\textwidth]{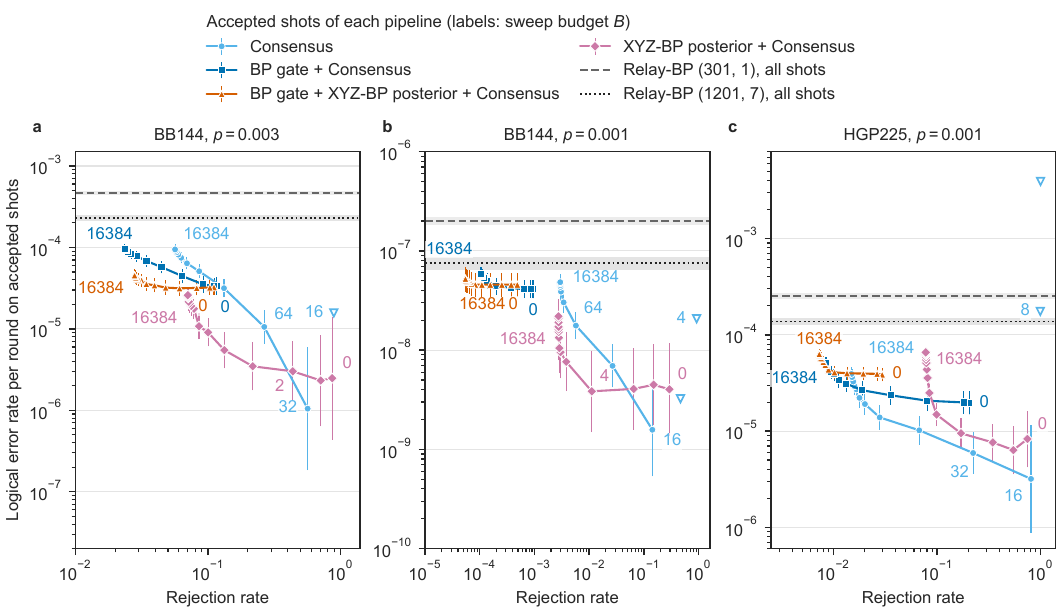}
  \caption{\textbf{Consensus matching used for post-selection.}
  Logical error rate per round $\epsL$ of the accepted shots against the rejection rate when the decoder runs without a fallback and accepts only the shots finished by the stages in front of the fallback.
  \textbf{a}~BB144 at $p=0.003$. \textbf{b}~BB144 at $p=0.001$. \textbf{c}~HGP225 at $p=0.001$.
  Each path has one point per sweep budget $B$, and some points are labeled with $B$ ($B=0$ uses the BP stages only).
  Error bars are Wilson 95\% intervals, and a point without logical errors is drawn as an open downward triangle at the upper end of its interval.
  Horizontal lines are the logical error rates of Relay-BP alone on all shots, with bands for the Wilson 95\% intervals.}
  \label{fig:postselection}
\end{figure}

Supplementary Fig.~\ref{fig:postselection} shows the logical error rate per round of the accepted shots against the rejection rate for the three settings, with one point per sweep budget $B$ for each path, together with the logical error rates of Relay-BP alone on all shots.
A smaller $B$ rejects more shots and gives a lower logical error rate on the accepted shots, and the two paths without a BP gate reach the lowest logical error rates.
For BB144 at $p=0.001$, the Consensus path rejects 0.6\% of the shots at $B=64$, and the accepted shots have a logical error rate per round of $1.8\times10^{-8}$, about one tenth of that of Relay-BP alone with the weak setting $\qty(R,S)=\qty(301,1)$ and about one quarter of that with the strong setting $\qty(R,S)=\qty(1201,7)$.
The XYZ-BP posterior + Consensus path reaches a comparable rejection rate of 1.1\% already at $B=4$, where the logical error rate per round is $4\times10^{-9}$, about 1/50 and 1/20 of the two Relay-BP values.

Several post-selection strategies have been proposed for QLDPC codes, such as cluster-based post-selection~\cite{lee2026efficient}, forced gap post-selection~\cite{wills2026forced} and argument reweighting~\cite{xie2026simple}.
For BB144 at $p=0.001$, a reduction of the logical error rate by a factor of about 100 has been reported at a rejection rate of about 0.2\% for cluster-based post-selection and about 0.02\% for argument reweighting~\cite{xie2026simple}.
In contrast, the present approach reaches a reduction by a factor of about 100 relative to Relay-BP alone with the weak setting $\qty(R,S)=\qty(301,1)$ only at a rejection rate of about 14\% (Consensus path at $B=16$).
The suppression obtained with consensus matching thus appears to fall short of those of these strategies.
The noise models and the baseline decoders differ, however, and we did not compare the strategies under identical conditions; consensus matching may also have strengths in other respects, such as the decoding time.
How exactly the performances differ and whether consensus matching can be used for post-selection in a better way are open problems.

% The figure does not fit below the text of this note; break the page here so that the page is not stretched.
\newpage

%% Each of Notes 4-6 and 8 starts on a new page so that its [H] figure stays with its text.
\newpage
%% ==================================================================
\section*{Supplementary Note 5: Certification gap and logical errors}

Agreement alone does not show that the agreed correction $\hat e$ solves the minimum-weight problem of Eq.~(1) of the main text, but the multipliers give a lower bound that can certify it.
The dual update keeps $\sum_{U\in\Vj{j}}\lam{U}{j}=0$ for every fault $j$, so every $e$ with $He=\sigma$ satisfies
\begin{align}
  \sum_{j}w_je_j
  &=\sum_{U\in\Ufam}\sum_{j:\,U\in\Vj{j}}\qty(\frac{w_j}{\abs{\Vj{j}}}+\lam{U}{j})e_j \nonumber\\
  &\ge\sum_{U\in\Ufam}\min_{x:\,H_Ux=\sigma_U}\sum_{j:\,U\in\Vj{j}}\qty(\frac{w_j}{\abs{\Vj{j}}}+\lam{U}{j})x_j,
  \label{eq:bound}
\end{align}
in the notation of the main text, where $\Vj{j}$ is the set of regions that see fault $j$, $H_U$ and $\sigma_U$ are the restrictions of $H$ and $\sigma$ to region $U$, and $\lam{U}{j}$ are the multipliers of the consensus algorithm.
The sum of the regional minima without the $\beta$ term therefore bounds the minimum weight from below.
We define the certification gap $g\ge0$ of an agreed correction $\hat e$ as the difference between its weight $\sum_jw_j\hat e_j$ and this bound; a shot is certified when $g=0$, in which case $\hat e$ is a minimum-weight solution.
Our implementation first rounds the fault weights $w_j$ to integers on a fixed scale and then evaluates both values exactly in integer arithmetic, so the certificate refers to this integer surrogate objective.

\begin{figure}[H]
  \centering
  \includegraphics[width=\textwidth]{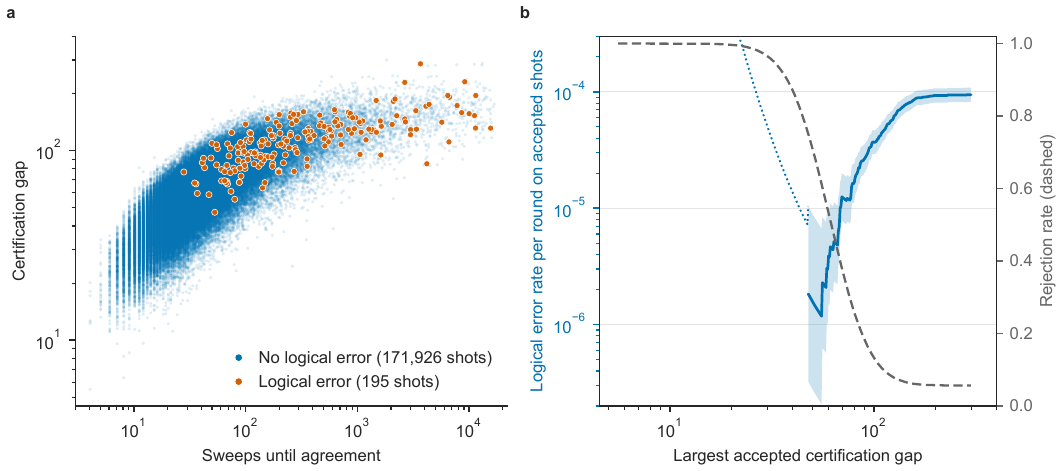}
  \caption{\textbf{Certification gap of the agreed shots.}
  BB144 at $p=0.003$ with physical weights, $\qty(\eta,\beta)=\qty(2,2.83)$ and $B=16384$, without a BP gate and without a fallback.
  \textbf{a}~Each point is one agreed shot, the horizontal axis is the number of sweeps until agreement and the vertical axis is the certification gap, both on logarithmic scales.
  Blue points are the 171,926 shots without a logical error, and orange points are the 195 shots with one.
  The 10,307 shots without agreement have no gap and are not shown.
  \textbf{b}~Post-selection by the gap: the agreed shots with a gap of at most the value on the horizontal axis are accepted.
  The solid line is the logical error rate per round of the accepted shots with its Wilson 95\% interval (left axis), and the dashed line is the rejection rate over all 182,428 shots, including those without agreement (right axis).
  Where no accepted shot has a logical error, the dotted line is the upper end of the Wilson 95\% interval.}
  \label{fig:gapsweeps}
\end{figure}

We compute the gap for BB144 at $p=0.003$ on 182,428 shots decoded by consensus matching alone, without a BP gate and without a fallback, with the $Q=3$ family, physical weights, $\qty(\eta,\beta)=\qty(2,2.83)$ and $B=16384$.
Of these shots, 172,121 (94.4\%) reach agreement, all with a positive gap, so no shot is certified, and 195 of the agreed shots have a logical error.
Supplementary Fig.~\ref{fig:gapsweeps}a shows the gap and the number of sweeps until agreement of every agreed shot.
Shots that agree later have larger gaps, and the logical errors concentrate where both the number of sweeps and the gap are large: no logical error occurs below 28 sweeps or below a gap of 47.
As a predictor of a logical error among the agreed shots, the gap has an area under the receiver operating characteristic curve (ROC-AUC) of 0.904 (DeLong 95\% interval 0.886--0.922): the fifth of the agreed shots with the largest gaps contains 163 of the 195 logical errors (84\%), and the fifth with the smallest gaps contains none.
Supplementary Fig.~\ref{fig:gapsweeps}b shows the logical error rate per round of the accepted shots when only the agreed shots with a gap of at most a threshold are accepted.
A smaller threshold rejects more shots and gives a lower logical error rate: accepting the half of all shots with the smallest gaps (a gap of at most 62) leaves 5 logical errors and a logical error rate per round of $4.6\times10^{-6}$, compared with $9.4\times10^{-5}$ for all agreed shots.
Computing the gap increases the total decoding time of consensus matching by a factor of 3.3 (measured on 2,048 shots).

% The figure does not fit below the text of this note; break the page here so that the page is not stretched.
\newpage

%% Each of Notes 4-6 and 8 starts on a new page so that its [H] figure stays with its text.
\newpage
%% ==================================================================
\section*{Supplementary Note 6: Memory strengths of Relay-BP for HGP225}

A Relay-BP~\cite{muller2025relay} setting includes the memory strength $\gamma_0$ of the initial iterations and the interval from which the later legs draw their memory strengths uniformly.
For BB144 we use $\gamma_0=0.125$ and the interval $[-0.24,0.66]$, which are the values of the Relay-BP paper for this code~\cite{muller2025relay}, and for HGP225 we determine the two by applying the procedure published in the GitHub repository of Relay-BP~\cite{muller2025relay} to the Z model of HGP225 at $p=0.001$.

\begin{figure}[H]
  \centering
  \includegraphics[width=\textwidth]{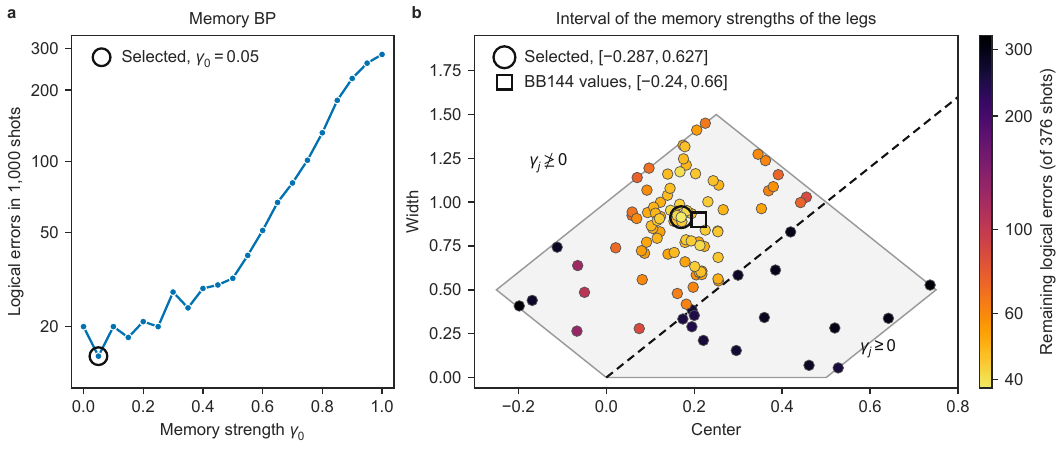}
  \caption{\textbf{Memory strengths of Relay-BP for HGP225 at $p=0.001$.}
  \textbf{a}~Logical errors of memory BP with 80 iterations and no legs on the same 1,000 shots against the memory strength $\gamma_0$.
  \textbf{b}~The 100 intervals evaluated in the search for the interval of the memory strengths of the legs, placed at their centers and widths.
  The color is the number of logical errors that Relay-BP with $\qty(R,S)=\qty(100,1)$ leaves on the 376 shots on which memory BP with $\gamma_0=0.05$ gives a logical error.
  Below the dashed line all memory strengths of an interval are non-negative, and the gray area is the search range (lower end point in $[-0.5,0.5]$, upper end point in $[0,1]$).
  The circle marks the selected interval and the square the interval used for BB144, which the search did not evaluate.}
  \label{fig:relaytuning}
\end{figure}

Supplementary Fig.~\ref{fig:relaytuning} shows the two steps of this procedure.
First, memory BP with 80 iterations and no legs is run with 21 values of $\gamma_0$ on the same 1,000 shots, and the value with the fewest logical errors, $\gamma_0=0.05$, is chosen (Supplementary Fig.~\ref{fig:relaytuning}a).
Second, Relay-BP with $\qty(R,S)=\qty(100,1)$ is run on the 376 of 25,000 shots on which memory BP with this $\gamma_0$ gives a logical error, and the two end points of the interval are optimized by differential evolution (TwoPointsDE of Nevergrad, 100 evaluations) to minimize the number of remaining logical errors (Supplementary Fig.~\ref{fig:relaytuning}b).
The selected interval $[-0.287,0.627]$ leaves 38 logical errors.

On 109,000 shots, Relay-BP with $\qty(R,S)=\qty(300,5)$ gives 101 logical errors with these values and 114 with the BB144 values; the paired 95\% interval of the difference of the logical error rates per shot, $[-3.9,1.5]\times10^{-4}$, contains zero.
All Relay-BP results for HGP225 in the main text use the values obtained with this procedure.

%% The structural-search note starts on a new page after the [H] figure of the previous note.
\newpage
%% ==================================================================
\section*{Supplementary Note 7: Detailed procedure of the descending-\texorpdfstring{$Q$}{Q} structural search}

This note describes every step of the descending-$Q$ search, which the Methods of the main text only outline, at the level of the implementation that we ran.

\subsubsection*{Notation and overview}
The notation follows the Results and Methods of the main text: the detector set $[M]$, the detector set $\partial j$ of fault $j$, the degree $k_j(U)=\abs{\partial j\cap U}$ of fault $j$ in a region $U$, the set $\mathcal{O}$ of detector orbits with $\mu_{jo}=\abs{\partial j\cap o}$, the lower bound $\ceil{\dmax/2}$, and the edge exposure score $S_Q$ with its coefficients $\qty(\kD,\kTwo,\kOne,\kO)$.
The state of the search is an ordered list $F$ of regions, each region is a union of orbits, and every move preserves the graphlike condition $k_j(\reg{a})\le2$.
We apply the formula of $S_Q$ unchanged to a list that does not yet cover all detectors and write $S(F)$ for the resulting score.
Further, $S(F,U)$ is the score of the list obtained by appending a region $U$ to $F$, and $\Delta_U(o)$ is the increase of the score when orbit $o$ is added to region $U$.
Let $\mathcal{C}_F$ be the set of orbits that $F$ does not cover.
We define a coverage bonus $\zeta_o=4\abs{o}/M$ for $o\in\mathcal{C}_F$ and $\zeta_o=0$ otherwise, and the value of a candidate $U$ for a new region as $\Phi_F(U)=S(F,U)+\sum_{o\in U}\zeta_o$.

The whole procedure is given in Supplementary Algorithm~\ref{salg:main}, which takes as inputs the search budgets $G$, $I_{\mathrm{g}}$, $I_{\mathrm{a}}$, $N_{\mathrm{node}}$ and $I_{\mathrm{r}}$ and the temperature schedule $\qty(T_i)$.
It first builds a covering family greedily and refines it, and then repeatedly removes one region, repairs the cover with the remaining regions and refines the result, until $Q$ reaches the lower bound or every repair attempt fails.

\begin{algorithm}[!htbp]
  \caption{Descending-$Q$ structural search in full (subroutines in Supplementary Algorithms~\ref{salg:greedy}--\ref{salg:refine})}\label{salg:main}
  \begin{algorithmic}[1]
    \Require $H$, priors $p$, orbits $\mathcal{O}$, coefficients $\qty(\kD,\kTwo,\kOne,\kO)$, seed, budgets $G$, $I_{\mathrm{g}}$, $I_{\mathrm{a}}$, $N_{\mathrm{node}}$, $I_{\mathrm{r}}$, temperatures $\qty(T_i)$
    \State $F\gets\qty()$ \Comment{ordered list of regions}
    \While{$F$ does not cover $[M]$} \Comment{greedy initialization}
      \For{$g=1,\dots,G$}
        \State $U_g\gets\Call{GreedyRegion}{F,\,I_{\mathrm{g}}}$
      \EndFor
      \State $g^\star\gets$ smallest $g$ maximizing $\qty(\mathbf{1}\qty[(F,U_g)\text{ covers }[M]],\,\Phi_F(U_g))$ \Comment{lexicographic}
      \State append $U_{g^\star}$ to $F$
    \EndWhile
    \State $F\gets\Call{Refine}{F,\,I_{\mathrm{r}}}$
    \While{$\abs{F}>\ceil{\dmax/2}$}
      \State $F^\star\gets$ none
      \For{$a=0,\dots,I_{\mathrm{a}}-1$}
        \State $F'\gets\Call{Repair}{F\setminus\reg{1+(a\bmod\abs{F})},\ \lfloor a/\abs{F}\rfloor,\ N_{\mathrm{node}}}$
        \If{$F'$ is not failure and ($F^\star$ is none or $S(F')>S(F^\star)$)}
          \State $F^\star\gets F'$
        \EndIf
      \EndFor
      \If{$F^\star$ is none} \Return $F$ \Comment{$Q$ not certified minimal} \EndIf
      \State $F\gets\Call{Refine}{F^\star,\,I_{\mathrm{r}}}$
    \EndWhile
    \State \Return $F$ \Comment{$Q=\ceil{\dmax/2}$ certified minimal}
  \end{algorithmic}
\end{algorithm}

\subsubsection*{Greedy initialization}
In each step that adds one region, $G$ candidate regions are built independently by \textsc{GreedyRegion} (Supplementary Algorithm~\ref{salg:greedy}), and one of them is selected by the following criteria, applied in this order.
A candidate that makes the list cover all detectors is preferred; within the same class, the candidate with the larger $\Phi_F$ is preferred; and a remaining tie goes to the candidate with the smaller index.
Each candidate is built by \textsc{Fill}, which repeatedly adds to the region an orbit that keeps it graphlike and has $\Delta_U(o)+\zeta_o>0$, chosen uniformly among the $\omega$ orbits with the largest values, until no such orbit is left.
The first fill uses $\omega=1$ and is thus purely greedy.
If the resulting region contains no orbit of $\mathcal{C}_F$, the candidate is rebuilt from one uncovered orbit drawn uniformly at random, which stays in the region throughout, so that every candidate covers at least one new orbit.
The candidate is then improved by $I_{\mathrm{g}}$ destroy-and-refill iterations.
Every 17th iteration restarts from the forced orbit, if any, and refills with $\omega=3$; every other iteration removes between two and nine randomly chosen orbits (fewer if the region is smaller) from the best region found so far and refills it, with $\omega=1$ in every third iteration and $\omega=3$ otherwise.
A refilled region replaces the best one if it contains an orbit of $\mathcal{C}_F$ and has a larger $\Phi_F$.
The coverage bonus is used only in the initialization.

\begin{algorithm}[!htbp]
  \caption{\textsc{Fill} and \textsc{GreedyRegion} subroutines of Supplementary Algorithm~\ref{salg:main}}\label{salg:greedy}
  \begin{algorithmic}[1]
    \Function{Fill}{$F$, $U$, $\omega$, $\zeta$} \Comment{grows region $U$ of $F$ in place}
      \Loop
        \State $\mathcal{E}\gets\qty{o\notin U: k_j(U\cup o)\le2\text{ for all }j,\ \Delta_U(o)+\zeta_o>0}$
        \If{$\mathcal{E}=\emptyset$} \Return \EndIf
        \State add to $U$ a uniform draw from the $\omega$ orbits of $\mathcal{E}$ with largest $\Delta_U(o)+\zeta_o$
      \EndLoop
    \EndFunction
    \Statex
    \Function{GreedyRegion}{$F$, $I_{\mathrm{g}}$}
      \State $\mathcal{C}_F\gets$ orbits not covered by $F$; $\zeta_o\gets4\abs{o}/M$ for $o\in\mathcal{C}_F$, otherwise $0$
      \State $\mathcal{P}\gets\emptyset$; $U\gets\emptyset$; \Call{Fill}{$F$, $U$, $1$, $\zeta$}
      \If{$U\cap\mathcal{C}_F=\emptyset$} \Comment{force coverage progress}
        \State $\mathcal{P}\gets\qty{o}$ for $o$ drawn uniformly from $\mathcal{C}_F$; $U\gets\mathcal{P}$; \Call{Fill}{$F$, $U$, $1$, $\zeta$}
      \EndIf
      \State $U_{\mathrm{best}}\gets U$
      \For{$i=0,\dots,I_{\mathrm{g}}-1$}
        \If{$i\bmod17=0$} \Comment{restart}
          \State $U\gets\mathcal{P}$; $\omega\gets3$
        \Else \Comment{destroy}
          \State draw $u$ uniformly from $\qty{0,\dots,7}$
          \State $\mathcal{D}\gets\min\qty(2+u,\abs{U_{\mathrm{best}}\setminus\mathcal{P}})$ orbits drawn uniformly from $U_{\mathrm{best}}\setminus\mathcal{P}$
          \State $U\gets U_{\mathrm{best}}\setminus\mathcal{D}$
          \State $\omega\gets1$ if $i\bmod3=0$, otherwise $\omega\gets3$
        \EndIf
        \State \Call{Fill}{$F$, $U$, $\omega$, $\zeta$} \Comment{refill}
        \If{$U\cap\mathcal{C}_F\ne\emptyset$ and $\Phi_F(U)>\Phi_F(U_{\mathrm{best}})$} $U_{\mathrm{best}}\gets U$ \EndIf
      \EndFor
      \State \Return $U_{\mathrm{best}}$
    \EndFunction
  \end{algorithmic}
\end{algorithm}

\subsubsection*{Region removal and repair}
From a family of $Q$ regions, attempt $a=0,\dots,I_{\mathrm{a}}-1$ removes region $1+(a\bmod Q)$ and repairs the remaining $Q-1$ regions by \textsc{Repair} (Supplementary Algorithm~\ref{salg:repair}).
If the remaining regions already form a graphlike family, they are used as they are.
Otherwise, the repair set $\mathcal{R}$ consists of the orbits that are no longer covered and of $e_b$ additional orbits, where $b=\lfloor a/Q\rfloor$ and $e_b$ cycles through the values 0, 4, 8, 16, 32, 64 and 128.
For odd $b$ the additional orbits are drawn from the orbits that share a fault with $\mathcal{R}$, if there are any, and otherwise from all orbits outside $\mathcal{R}$ that are touched by some fault.
The orbits of $\mathcal{R}$ are removed from every region, and a depth-first backtracking search (\textsc{Assign}) then places each orbit of $\mathcal{R}$ into exactly one region.
The next orbit to place is the one with the fewest admissible regions (the minimum-remaining-values rule, MRV), where ties are broken in favor of the orbit with more incident faults and then by a random key.
The admissible regions are tried in decreasing order of $\Delta_U(o)$ perturbed by Gumbel noise of scale 0.002, and an attempt fails once the search has visited $N_{\mathrm{node}}$ nodes.
Among the successful attempts, the family with the highest $S_{Q-1}$ is selected, the earliest one in the case of a tie, and if all attempts fail, the search ends at the current $Q$.

\begin{algorithm}[!htbp]
  \caption{\textsc{Repair} subroutine of Supplementary Algorithm~\ref{salg:main}}\label{salg:repair}
  \begin{algorithmic}[1]
    \Function{Repair}{$F$, $b$, $N_{\mathrm{node}}$} \Comment{$F$ has $Q-1$ regions}
      \If{$F$ is a graphlike family} \Return $F$ \EndIf
      \State $\mathcal{R}\gets$ orbits not covered by $F$ \Comment{repair set}
      \State $e_b\gets$ entry $b\bmod7$ of $\qty(0,4,8,16,32,64,128)$
      \For{$e_b$ repetitions} \Comment{enlarge the repair set}
        \State $\mathcal{E}\gets$ orbits outside $\mathcal{R}$ that share a fault with $\mathcal{R}$ if $b$ is odd, otherwise $\emptyset$
        \If{$\mathcal{E}=\emptyset$} $\mathcal{E}\gets$ orbits outside $\mathcal{R}$ touched by some fault \EndIf
        \If{$\mathcal{E}=\emptyset$} \textbf{break} \EndIf
        \State add to $\mathcal{R}$ an orbit drawn uniformly from $\mathcal{E}$
      \EndFor
      \State remove every $o\in\mathcal{R}$ from every region of $F$
      \State draw $\xi_o$ uniformly from $(0,1)$ for each $o\in\mathcal{R}$; $n_{\mathrm{node}}\gets0$
      \State \Return \Call{Assign}{$F$, $\mathcal{R}$}
    \EndFunction
    \Statex
    \Function{Assign}{$F$, $\mathcal{R}'$} \Comment{places the orbits of $\mathcal{R}'$ one at a time}
      \If{$\mathcal{R}'=\emptyset$} \Return $F$ if it is a graphlike family, otherwise failure \EndIf
      \State $\mathcal{A}(o)\gets\qty{U\in F: k_j(U\cup o)\le2\text{ for all }j}$ for each $o\in\mathcal{R}'$
      \If{$\mathcal{A}(o)=\emptyset$ for some $o\in\mathcal{R}'$} \Return failure \EndIf
      \State $o^\star\gets$ the $o\in\mathcal{R}'$ with the smallest $\abs{\mathcal{A}(o)}$ \Comment{MRV}
      \Statex \hspace{\algorithmicindent}\hspace{\algorithmicindent}ties: more incident faults first, then smaller $\xi_o$
      \For{$U\in\mathcal{A}(o^\star)$ in decreasing order of $\Delta_U(o^\star)+0.002\,\nu_U$, $\nu_U\sim\mathrm{Gumbel}(0,1)$}
        \If{$n_{\mathrm{node}}=N_{\mathrm{node}}$} \Return failure from \textsc{Repair} \EndIf
        \State $n_{\mathrm{node}}\gets n_{\mathrm{node}}+1$; add $o^\star$ to $U$
        \State $F'\gets\Call{Assign}{F,\,\mathcal{R}'\setminus\qty{o^\star}}$
        \If{$F'$ is not failure} \Return $F'$ \EndIf
        \State remove $o^\star$ from $U$ \Comment{backtrack}
      \EndFor
      \State \Return failure
    \EndFunction
  \end{algorithmic}
\end{algorithm}

\subsubsection*{Refinement and order of the regions}
At every $Q$, \textsc{Refine} performs simulated annealing with $I_{\mathrm{r}}$ proposals (Supplementary Algorithm~\ref{salg:refine}).
Every sixth proposal changes the set of regions that contain one randomly chosen orbit to the admissible set that increases the score the most, and leaves the family unchanged if no set increases the score.
For $Q\le8$ all nonempty sets of regions are examined, and for larger $Q$ only the sets that differ from the current one by one addition, one removal or one move.
Each of the other proposals takes one randomly chosen region, removes from it the orbits that also lie in another region, and refills it by \textsc{Fill} with $\omega=3$ and without the coverage bonus; a refill that does not give a graphlike family is discarded.
A proposal that changes the score by $\Delta<0$ is accepted with probability $e^{\Delta/T_i}$ according to the Metropolis rule, where the temperature schedule $\qty(T_i)$ is an input of the algorithm, and the family with the highest score encountered is returned.
Finally, the order of the regions, which affects only the overlap term of $S_Q$, is optimized: for $Q\le8$ by comparing all $Q!$ orders, and otherwise by swapping pairs of regions that improve this term, for up to 10 passes.

\begin{algorithm}[!htbp]
  \caption{\textsc{Refine} subroutine of Supplementary Algorithm~\ref{salg:main}}\label{salg:refine}
  \begin{algorithmic}[1]
    \Function{Refine}{$F$, $I_{\mathrm{r}}$} \Comment{uses the temperatures $\qty(T_i)$}
      \State $F_{\mathrm{cur}}\gets F$; $F_{\mathrm{best}}\gets F$; $Q\gets\abs{F}$
      \For{$i=0,\dots,I_{\mathrm{r}}-1$}
        \If{$i\bmod6=5$} \Comment{membership move}
          \State $o\gets$ orbit drawn uniformly from $\mathcal{O}$
          \If{$Q\le8$}
            \State $\mathcal{W}\gets$ all nonempty sets of regions
          \Else
            \State $\mathcal{W}\gets$ sets one addition, removal or move away from the regions of $o$
          \EndIf
          \State $F'\gets F_{\mathrm{cur}}$
          \For{$W\in\mathcal{W}$}
            \State $F''\gets F_{\mathrm{cur}}$ with $o$ placed in exactly the regions of $W$
            \If{$F''$ is a graphlike family and $S(F'')>S(F')$} $F'\gets F''$ \EndIf
          \EndFor
        \Else \Comment{region refill}
          \State $U\gets$ region drawn uniformly from $F_{\mathrm{cur}}$; $F'\gets F_{\mathrm{cur}}$
          \State remove from $U$ every orbit that also lies in another region of $F'$
          \State \Call{Fill}{$F'$, $U$, $3$, $0$}
          \If{$F'$ is not a graphlike family} $F'\gets F_{\mathrm{cur}}$ \EndIf
        \EndIf
        \State $\Delta\gets S(F')-S(F_{\mathrm{cur}})$; draw $u$ uniformly from $(0,1)$
        \If{$\Delta\ge0$ or $u<e^{\Delta/T_i}$} $F_{\mathrm{cur}}\gets F'$ \Comment{Metropolis acceptance} \EndIf
        \If{$S(F')>S(F_{\mathrm{best}})$} $F_{\mathrm{best}}\gets F'$ \EndIf
      \EndFor
      \If{$Q\le8$} \Comment{order polish}
        \State reorder $F_{\mathrm{best}}$ by the best of all $Q!$ orders for the overlap term of $S_Q$
      \Else
        \State swap pairs of regions of $F_{\mathrm{best}}$ that lower this term, for up to 10 passes
      \EndIf
      \State \Return $F_{\mathrm{best}}$
    \EndFunction
  \end{algorithmic}
\end{algorithm}

\subsubsection*{Parameters}
All runs use $\qty(G,I_{\mathrm{g}},I_{\mathrm{a}},N_{\mathrm{node}},I_{\mathrm{r}})=\qty(4,1{,}000,32{,}768,2{,}000,64{,}000)$ and the temperatures $T_i=0.004\times0.995^{\,i\bmod60}$.
This schedule decreases from 0.004 to about 0.003 over 60 proposals and then returns to 0.004.

\subsubsection*{Incremental scores and random numbers}
When the set of regions that contain one orbit changes, the change of $S_Q$ is determined by the regions of that orbit and by the degrees, in each region, of the faults with $\mu_{jo}>0$.
Within \textsc{Fill} and \textsc{Assign} the score is therefore updated incrementally, whereas the comparisons between candidates and between proposals recompute it from scratch.
Comparisons of scores and tests of positivity use a tolerance of $10^{-10}$.
The random numbers come from ChaCha12 streams determined by the seed, the stage, $Q$ and the index of the attempt, and attempts that are run in parallel are applied in the order of their indices, so the result is deterministic for each seed and does not depend on the number of workers.

%% Each of Notes 4-6 and 8 starts on a new page so that its [H] figure stays with its text.
\newpage
%% ==================================================================
\section*{Supplementary Note 8: Grid search for the step sizes \texorpdfstring{$(\eta,\beta)$}{(eta, beta)}}

\begin{figure}[H]
  \centering
  \includegraphics[width=\textwidth]{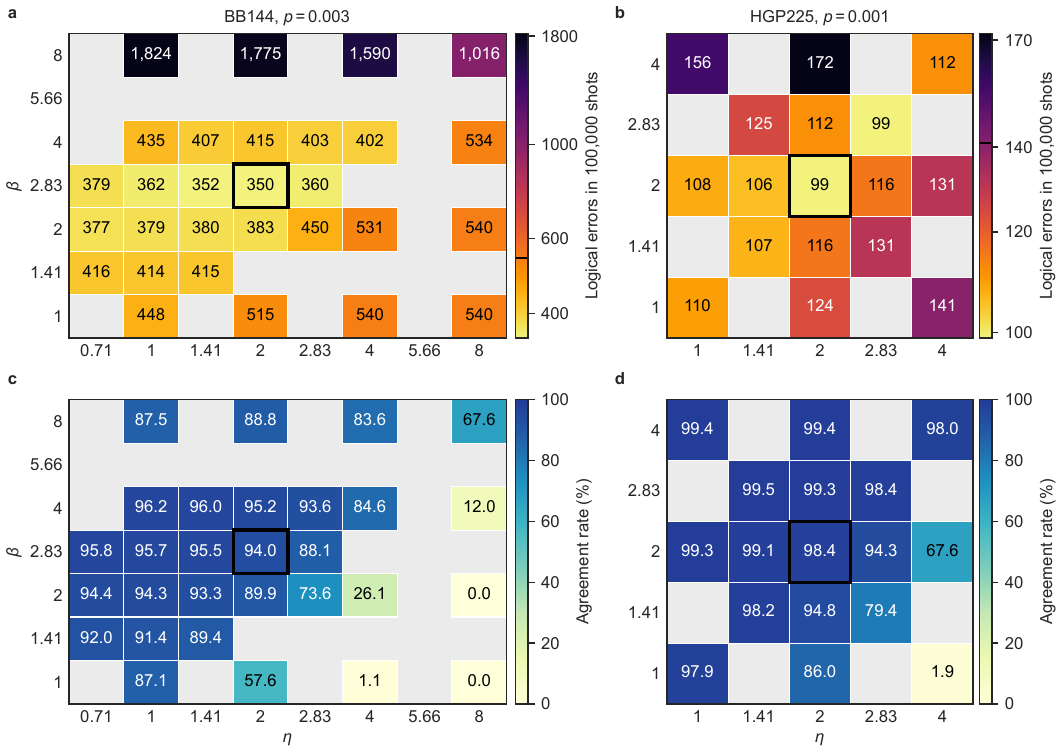}
  \caption{\textbf{Grid search for the step sizes $\qty(\eta,\beta)$.}
  \textbf{a},~\textbf{b}~Number of logical errors in 100,000 shots at each grid point for BB144 at $p=0.003$ and HGP225 at $p=0.001$, with physical weights, no BP gate, $B=2048$ and the fallback $\qty(R,S)=\qty(301,1)$.
  \textbf{c},~\textbf{d}~Agreement rate at the same grid points.
  Gray cells were not evaluated, and the cell with the thick outline is the selected point.
  The line on each color bar of \textbf{a} and \textbf{b} marks the number of logical errors of the fallback alone (540 and 141).}
  \label{fig:etabeta}
\end{figure}

Supplementary Fig.~\ref{fig:etabeta} shows the grid search for the step sizes $\qty(\eta,\beta)$ of consensus matching that is described in the Methods of the main text.
At every grid point we decode the same 100,000 shots with physical weights, no BP gate, $B=2048$ and the fallback $\qty(R,S)=\qty(301,1)$, and we choose the point with the fewest logical errors, breaking ties by the higher agreement rate and then by the smaller mean number of sweeps.
The search starts from the grid $\qty{1,2,4,8}^2$ for BB144 and $\qty{1,2,4}^2$ for HGP225 and then evaluates the $3\times3$ neighborhood of the best point with spacing $\sqrt2$, moving the neighborhood until the best point lies at its center.
For BB144 at $p=0.003$ with the $Q=3$ family, the search evaluates 29 points and selects $\qty(2,2.83)$ with 350 logical errors, against 540 for the fallback alone and up to 1,824 at the other grid points.
For HGP225 at $p=0.001$ with the $Q=6$ family, it evaluates 17 points; $\qty(2,2)$ and $\qty(2.83,2.83)$ both give 99 logical errors, against 141 for the fallback alone and up to 172 at the other grid points, and the higher agreement rate (98.401\% against 98.392\%) selects $\qty(2,2)$.
When $\beta$ is small compared with $\eta$, few shots reach agreement and the number of logical errors approaches that of the fallback alone, whereas a large $\beta$ gives more logical errors than the fallback alone although most shots reach agreement.
The grid values 0.71, 1.41 and 2.83 are the rounded values that were passed to the decoder.

\bibliography{references}